\documentclass[11pt]{article}
\usepackage{amsmath,mathrsfs,amssymb,amsthm,geometry,graphicx,booktabs,float}
\usepackage[authoryear,round]{natbib}
\usepackage[hidelinks]{hyperref}
\newcommand{\Lie}{\mathcal L}
\newcommand{\R}{\mathcal R}
\newtheorem{proposition}{Proposition}
\newtheorem{theorem}{Theorem}
\title{Configurational Mechanics of Interacting Structural Incompatibilities in Solids}
\author{Lev Steinberg\\Retired Professor of Mathematics\\University of Puerto Rico at Mayag\"uez\\Present address: Lexington, Kentucky, USA\\\href{mailto:lev.steinberg@upr.edu}{\texttt{lev.steinberg@upr.edu}}}
\date{}
\begin{document}
\maketitle
\begin{center}\textit{Dedicated to the memory of Professor Robert V. Kohn.}\end{center}
\noindent\textit{Running title: Configurational Mechanics of Interacting Structural Incompatibilities}\par
\begin{abstract}
We develop a configurational theory of interacting structural incompatibilities in solids, distinguishing mesoscopic translational and rotational organization from finer microscopic incompatibility characteristics. From a common stored energy, we derive mesoscopic and microscopic configurational forces and identify contributions of regular stresses, couple stresses and structural excitation. The dissipative evolution distinguishes intrinsic incompatibility generation from configurational redistribution and establishes reciprocal interactions between the two structural levels. A reduced axial model demonstrates microscopically induced mesoscopic incompatibility generation and yields a mode-dependent instability threshold at an equilibrium with a maintained microscopic source. We establish linear well-posedness in mixed-order Sobolev spaces and demonstrate failure of equal-order regularity under nonzero microscopic transport coupling. Local nonlinear well-posedness is established for an invariant microscopic family. Computational investigations distinguish direct configurational transport from indirect effects on mesoscopic curvature production and demonstrate compression, dispersion and relative spatial redistribution. Axial and radial models illustrate predominantly interior microscopic organization and exterior microscopic enrichment, respectively. The investigation concerns regular structural incompatibilities in cohesive solids; unrestricted nonlinear well-posedness and singular limits remain open.
\end{abstract}
\section{Introduction}
In a solid with internal structure, changes in the spatial arrangement of defects can alter the subsequent deformation even without a change in the imposed mechanical loading. The principal objective is to determine how reciprocal interactions between mesoscopic and microscopic material structures influence the generation and spatial redistribution of structural incompatibilities. In particular, we ask how microscopic characteristics modify mesoscopic production and how evolving mesoscopic geometry modifies microscopic sources, including their relative organization within, near and outside mesoscopic regions. We investigate relative motion, compression, dispersion and the regularity and stability of the resulting evolution. The distinction between scalar and density transport is relevant more generally to coupled dissipative systems with internal variables.
Material forces associated with defects and evolving internal configurations have a well-established variational and mechanical foundation in the work of \citet{eshelby} and \citet{gurtin2000}. Riemann--Cartan descriptions of distributed defects give geometrical interpretations of torsion and curvature \citep{kadic,yavaridislocation,yavaridisclination}. Configurational forces and moments in micropolar and other microcontinuum theories have been obtained by Noether-type methods \citep{lazar2007,lazarmicro}. In field dislocation mechanics, \citet{acharya2001} treats dislocation generation and motion as constitutive processes. \citet{fressengeas2011} develop coupled dislocation and disclination transport with thermodynamic driving forces; their coupling of defect generation and transport is especially relevant to the present question. The finite-deformation extension of \citet{acharya2004} derives driving forces for dislocation motion and nucleation, including a nonlinear counterpart of the Peach--Koehler force. \citet{taupin2013} demonstrate instability of grain-boundary disclination configurations, couple-stress-driven relaxation and generation of relaxation dislocations. Thus configurational forces in micropolar elasticity, energetic defect motion, interaction of translational and rotational defects, and defect-induced instability are established concepts. The distinguishing feature of our formulation is the use of independent mesoscopic and microscopic structural characteristics, with microscopic nonclosure measured relative to the evolving mesoscopic geometry. Separate configurational forces derived from a common stored energy permit analysis of reciprocal excitation, relative structural redistribution, structural instability and mathematical well-posedness. Related developments include Cosserat crystal plasticity with phase-field grain-boundary migration \citep{ask2018}, finite-deformation dislocation thermomechanics \citep{limachaves2025} and nonlinear micromorphic regularization \citep{forest2016}. The comparison is structural, not a claim of equivalence or priority over all multiscale alternatives.

The Cosserat theory \citep{cosserat,eringen}, continuous-dislocation geometry \citep{bilby}, material inhomogeneity \citep{maugin}, and geometric elasticity \citep{marsdenhughes} provide the foundations. The hierarchy is phenomenological, not an atomistic homogenization.

Mathematically, the dissipative formulation belongs to the broader class of generalized gradient systems for material evolution \citep{mielke}. Such a representation supplies an energy inequality, not in itself existence or continuous dependence. We use well-posedness in the sense of \citet{hadamard}: existence, uniqueness and continuous dependence on initial data in specified spaces, with function spaces chosen according to the differential orders of the actual evolution equations. Here two geometrically distinct components of a microscopic two-form have different regularity requirements; we derive the relevant linear result explicitly and then examine a nonlinear invariant family.

The present investigation builds upon the mesoelastic theory of distributed defects \citep{steinberg} and the multilevel variational description of material deformation \citep{paper3,paper3a}. Whereas the preceding configurational study primarily examines the influence of relative structural organization on mechanical response and memory, the present work investigates spatial evolution of structural incompatibilities themselves, including reciprocal excitation, mode-dependent instability, differential regularity, nonlinear well-posedness and redistribution relative to mesoscopic structures. It distinguishes direct mesoscopic transport from the indirect effect of microscopic redistribution on mesoscopic excitation.

We use structural incompatibilities as the general term for the incompatibility characteristics of the material structures, distinguishing mesoscopic torsion and curvature, independent microscopic two-forms, and their induced microscopic sources. We use redistribution to mean changes in spatial organization, including translation, concentration, dispersion and changes of relative location. Amplitude change at fixed normalized profile is not by itself concentration. We obtain the following principal results: (i) a variational separation of intrinsic and configurational driving and an energy dissipation identity; (ii) compatibility preservation under pure mesoscopic transport and a process of microscopically induced incompatibility generation; (iii) an axial family closed under the selected independent generators; and (iv) quantitative comparison of direct and indirect effects on curvature production. We supply the definitions and rate laws needed to reproduce its calculations without access to companion manuscripts. The scope is regular fields in a cohesive solid, not fracture or singular defect carriers. In addition to (i)--(iv), we establish a mode-specific instability threshold, a mixed-Sobolev linear well-posedness theorem with an equal-regularity counterexample, and local nonlinear well-posedness of a parabolic--transport invariant microscopic family. Independent numerical mode tests and a nonlinear density-redistribution example connect these results to the material motion.
\section{Geometrical description of structural incompatibilities}
We use the standard differential-geometrical definitions of forms, bundle connections, and flows (see, for example, \citealp{lee}). Let $\mathcal B$ be an oriented smooth three-dimensional reference material manifold representing a physical body with internal structures at different characteristic scales. Equip it with a fixed smooth reference metric and volume form for energetic comparisons. Let $E\to\mathcal B$ be a rank-three oriented Euclidean vector bundle. A mesoscopic coframe is a section of $T^*\mathcal B\otimes E$ that is an orientation-preserving isomorphism on each tangent space; the metric-compatible connection is represented locally by skew connection one-forms. The existence of this coframe requires $E\simeq T\mathcal B$ as oriented bundles. The coframe describes local translational material organization and the connection describes relative rotations of neighboring internal elements. Torsion and curvature quantify translational and rotational nonclosure; the independent microscopic two-forms describe further incompatibilities relative to that mesoscopic geometry. These are continuum representations of material structure, not experimentally calibrated atomistic fields.

\subsection*{Physical meaning of the two internal scales}
A material element at the macroscopic observation scale can contain an organized substructure of intermediate characteristic size (for example a region of lattice misorientation or a defect-rich region) and finer incompatibilities within and around it. We use mesoscopic for the intermediate description and microscopic for the finer description; neither word fixes a universal numerical length. The coframe gives a local translational organization and the connection provides rotational comparison between neighboring mesoscopic elements. They are independent because rotations of the local organization need not follow from its translational deformation alone. The microscopic two-forms represent directed translational and rotational incompatibility content through oriented material surfaces, measured in the internal frame of that mesoscopic organization. This finer content may vary while the mesoscopic coframe and connection are held fixed. In particular, the finer incompatibilities need not be reconstructible from mesoscopic torsion and curvature. To compare these finer characteristics across a material volume, ordinary differentiation is insufficient because neighboring internal frames may differ in orientation. We use the mesoscopic connection to compare internal components and the mesoscopic coframe to account for the coupling of translational and rotational characteristics. The resulting departure from covariant closure provides additional information about their spatial organization. The microscopic description retains incompatibility content rather than reconstructing a complete finer-scale coframe and connection. Independence of the selected fields therefore does not imply independence of their induced sources or of their energetic and kinetic responses.

This choice of kinematic variables is a constitutive modeling assumption, motivated by the need to describe relative internal rearrangement. It is not an assertion that every material possesses precisely two internal scales or that the selected fields are unique experimental observables. Scale-dependent material moduli and mobilities would require calibration or coarse-graining; the axial example below uses nondimensional values and contains no derived scale-separation parameter. The term compatible is used locally in the sense of vanishing torsion and curvature; it does not exclude global holonomy or imply a global compatible embedding on a topologically nontrivial body.

\subsection{Independent fields and induced characteristics}
The compatible primary fields, in a local material frame, are a macroscopic placement $\varphi:\mathcal B\to\mathbb \R^3$ and a rotational field $Q_c:\mathcal B\to SO(3)$, with $e_c=Q_c^{-1}d\varphi$ and $\omega_c=Q_c^{-1}dQ_c$. The placement is assumed locally orientation preserving. These forms describe the macroscopic translational and rotational configuration; direct differentiation gives $de_c+\omega_c\wedge e_c=0$ and $d\omega_c+\omega_c\wedge\omega_c=0$. They are fixed in the internal evolution problem considered here. The mesoscopic material connection $\omega_d$ is not required to coincide with the compatible rotational connection $\omega_c$. The independent internal fields are $e_d,\omega_d,T_s,\Omega_s$. In particular, $T_s,\Omega_s$ are independent two-forms, not the field strengths of a newly introduced microscopic coframe and connection. Put $D=D_d$, the covariant exterior derivative associated with the mesoscopic connection. Torsion measures the local failure of translational closure under comparison by the connection; curvature measures the infinitesimal failure of rotational comparison around a loop to return the original orientation. The microscopic source forms measure departure from the corresponding covariant closure conditions. The induced characteristics are
\begin{align}
T_d&=de_d+\omega_d\wedge e_d,&\Omega_d&=d\omega_d+\omega_d\wedge\omega_d,\\
S&=DT_s-\Omega_s\wedge e_d,&\R&=D\Omega_s.
\end{align}
They obey $DT_d=\Omega_d\wedge e_d$ and $D\Omega_d=0$. The microscopic three-forms are nonclosure characteristics, not temporal production rates. In particular, $(T_s,\Omega_s)=(T_d,\Omega_d)$ implies $S=\R=0$ by the Bianchi identities. The converse need not hold: vanishing sources express covariant closure, not absence of microscopic incompatibility content. The coframes remain invertible and connections skew. All local comparisons of internal indices are in a common frame, using a fixed identification of the macroscopic internal frame bundle with the mesoscopic one wherever their components are compared. Under local internal frame rotations the coframe and microscopic fields transform covariantly and the connection by the usual gauge transformation law. The induced torsion and source forms transform in the vector representation, and the curvature and rotational source in the adjoint representation. Energy expressions using invariant internal contractions and consistently transformed reference data do not depend on the local internal frame. The time evolution below is expressed in a fixed temporal gauge. A simultaneous passive change of material coordinates acts on all material data and is distinct from the active configurational motions considered here.

Throughout the geometrical and variational development, fields, constitutive functions and admissible variations are assumed sufficiently smooth for the indicated operations; in particular one may initially use smooth fields. These assumptions do not establish existence, uniqueness or continuous dependence of the evolution. Sobolev and H\"older spaces are introduced in the analytical investigations according to the differential orders and topology of the particular problem. On a compact smooth three-dimensional body, $H^s$ embeds into $C^0$ for $s>3/2$ and into $C^1$ for $s>5/2$ \citep{adams,evans,taylor}; nondegeneracy is open in the continuous topology. First derivatives of $H^s$ fields generally belong to $H^{s-1}$, and velocity regularity must be controlled separately. After choosing a reference connection, connections form an affine space; the other fields are bundle sections. The admissible configuration space $\mathcal Q$ is locally described by these sections subject to nondegeneracy and boundary constraints. Its tangent directions are variations of sections, not material tangent vectors on $\mathcal B$. The subset $\mathcal C_d=\{Q:T_d=\Omega_d=0\}$ is not assumed to be a smooth submanifold.

\subsection{Covariant organization of microscopic sources}
For the particular proportional configuration $T_s=\alpha T_d$, $\Omega_s=\alpha\Omega_d$ with smooth scalar $\alpha$, the Bianchi identities give
\begin{equation}
S=d\alpha\wedge T_d,\qquad \R=d\alpha\wedge\Omega_d.
\end{equation}
In this proportional regime the microscopic sources can occur in a transition layer where $d\alpha\neq0$. Nonzero tangential traces of the mesoscopic strengths are needed; a normal factor may annihilate their wedge products. The identity does not imply that actual coupled evolution selects proportionality or boundary confinement. For source components defined by $S=s\,dV$ and $\R=r\,dV$, signs of individual internal components depend on the frame. Relative orientation is meaningful through invariant pairings, for example $\langle s_1,s_2\rangle_E$ in a common fiber or after specified covariant comparison. Scalar signed examples below use a fixed internal frame.

\subsection*{Notation key}
\begin{center}\small
\begin{tabular}{@{}ll@{}}\toprule
Symbol & Meaning in the general formulation\\\midrule
$e_c,\omega_c$ & Compatible macroscopic coframe and connection\\
$e_d,\omega_d$ & Independent mesoscopic coframe and connection\\
$T_d,\Omega_d$ & Mesoscopic torsion and curvature (two-forms)\\
$T_s,\Omega_s$ & Independent microscopic characteristics (two-forms)\\
$S,\R$ & Microscopic nonclosure sources (three-forms)\\
$D,\iota_v,\Lie_v^D$ & Covariant derivative, contraction, covariant Lie derivative\\
$\Sigma,M$ & Regular force and couple stress conjugates\\
$H,O; A,B; U,V$ & Mesoscopic, direct microscopic, and source conjugates\\
$F_T,F_\Omega$ (also $P,Q$ locally) & Total microscopic excitation forces and couples\\
$f_d,f_s$ & Configurational driving covectors for positive pullback\\
$v_d,v_s; V_d,V_s$ & Generator velocities; physical velocities $V_i=-v_i$\\
$\chi_d,\chi_s$ & Configurational transport mappings\\
$V_{\rm rel}$ & Relative physical velocity $V_s-V_d$\\
$J_d,K_d,J_s,K_s$ & Intrinsic structural rates\\
$\mathcal T_d,\mathcal T_s$ & Configurational transport operators\\
$\mathcal L_d,\mathcal L_s$ & Configurational mobility operators\\\bottomrule
\end{tabular}
\end{center}
The axial reduction introduces scalar coefficients and perturbation symbols locally; in particular its $P,Q$ are not the general excitation one-forms. The source conjugate $V$ without a structural subscript is not a velocity.
\section{Interactions between structural incompatibilities}

The three descriptions concern the same material body, rather than three physically independent continua. Internal rearrangement can change stored energy at fixed macroscopic deformation, and mechanical deformation can change the energetic conditions for internal rearrangement. An energetic conjugate is the coefficient pairing with a variation of a specified characteristic in the first variation of energy. For example, the torsion conjugate measures the first-order energy response to a torsion variation with the other constitutive arguments fixed.

The common stored-energy three-form is $W(e_c,\omega_c,e_d,\omega_d,T_d,\Omega_d,T_s,\Omega_s,S,\R)$. We define the energetic conjugates by the following constitutive differential
\begin{align}
\delta W_c={}&-\delta e_c^i\wedge\Sigma_{ci}-\tfrac12\delta\omega_c{}^i{}_j\wedge M_c{}^j{}_i,\\
\delta W_d={}&-\delta e_d^i\wedge\Sigma_{di}-\tfrac12\delta\omega_d{}^i{}_j\wedge M_d{}^j{}_i\notag\\
&+\delta T_d^i\wedge H_i+\tfrac12\delta\Omega_d{}^i{}_j\wedge O^j{}_i,\\
\delta W_s={}&\delta T_s^i\wedge A_i+\tfrac12\delta\Omega_s{}^i{}_j\wedge B^j{}_i\notag\\
&+U_i\delta S^i+\tfrac12 V^j{}_i\delta \R^i{}_j.
\end{align}
Here $H,O$ are mesoscopic excitation stress and excitation couple stress; $A,B$ are microscopic two-form conjugates, and $U,V$ are microscopic source excitation forces and couples. These must not be identified with configurational driving densities. The conjugate forms have complementary degrees: $\Sigma,M$ are two-forms, $H,O,A,B$ are one-forms, and $U,V$ are zero-forms, so each paired variation is an energy three-form. Their physical dimensions are determined by requiring each integrated product to have dimensions of energy; rotational variables are measured in radians, with the skew-pair factor avoiding double counting. In the reduced example all coefficients are nondimensionalized. The level-wise differential expressions group contributions to the common energy differential; they need not be separately integrable unless an additive constitutive decomposition is specified. The induced variations, including all geometric cross terms, are
\begin{align}
\delta T_d&=D\delta e_d+\delta\omega_d\wedge e_d,\quad \delta\Omega_d=D\delta\omega_d,\\
\delta S&=D\delta T_s+\delta\omega_d\wedge T_s-\delta\Omega_s\wedge e_d-\Omega_s\wedge\delta e_d,\\
\delta \R&=D\delta\Omega_s+[\delta\omega_d,\Omega_s].
\end{align}
Because torsion, curvature and microscopic sources are derived fields, varying an independent coframe or connection changes several energy arguments simultaneously. We collect all these contributions into the energy covectors (the coefficients of the first variation with respect to the independent fields). With compactly supported variations or appropriate boundary conditions, integration by parts gives the energy covectors
\begin{align}
\mathcal E_{ei}&=-\Sigma_{di}+DH_i-U_j\Omega_s{}^j{}_i,\\
\mathcal E_\omega{}^j{}_i&=-M_d{}^j{}_i+DO^j{}_i+e_d^j\wedge H_i-e_d^i\wedge H_j\notag\\
&\quad+T_s^jU_i-T_s^iU_j+[\Omega_s,V]^j{}_i,\\
\mathcal E_{Ti}&=A_i-DU_i,\\
\mathcal E_\Omega{}^j{}_i&=B^j{}_i-DV^j{}_i-e_d^jU_i+e_d^iU_j.
\end{align}
The mesoscopic strengths $T_d,\Omega_d$ are always determined by $e_d,\omega_d$. Their origin, however, may be a preexisting incompatible mesoscopic geometry, intrinsic response to mechanical loading, microscopic excitation, or a combination. These are not additive independent geometries. They can be distinguished by decomposing energy covectors according to contributions to the same energy. For an additive energy split, the negative energy covectors and their linear projections add at the current state; evolving geometries do not obey linear superposition.

\subsection{Influence of microscopic sources on mesoscopic energy variation}
At fixed microscopic two-forms, $\delta_dS=\delta\omega_d\wedge T_s-\Omega_s\wedge\delta e_d$ and $\delta_d\R=[\delta\omega_d,\Omega_s]$. Even an additive microscopic energy proportional to $|S|^2+|\R|^2$ has nonzero mesoscopic variations through these terms. For a fixed reference pairing and volume, these contributions are precisely the cross terms in the covectors derived above. If the pairing or volume depends on the evolving geometry, their variations must also be retained. This is distinct from introducing an independent phenomenological coupling term.
\begin{proposition}[Reciprocal source excitation]
For a differentiable source energy with fixed reference pairings and volume, the mesoscopic variation at fixed microscopic two-forms is
\begin{equation}
\delta_d\Pi_s=\int_{\mathcal B}\left[U_i(\delta\omega_d\wedge T_s-\Omega_s\wedge\delta e_d)^i+\tfrac12 V^j{}_i[\delta\omega_d,\Omega_s]^i{}_j\right].
\end{equation}
Here the statement concerns an energy depending on the microscopic fields through $T_s,\Omega_s,S,\R$ only. The variation need not vanish at $T_d=\Omega_d=0$.
\end{proposition}
\begin{proof}
Hold $T_s,\Omega_s$ fixed in the displayed constitutive differential and insert the variations of the covariant source forms. The remaining terms involve the independent mesoscopic variations and can be nonzero even at a compatible mesoscopic state; the explicit example in Section~\ref{sec:eight} verifies this possibility. If the energy has additional direct mesoscopic dependence, its corresponding differential must also be included.
\end{proof}

\section{Configurational forces and structural redistribution}
In particular, the microscopic sources contribute directly to the mesoscopic covectors. Let $F=-\mathcal E$ denote the negative energy covector. We first define the motion to which the configurational forces are conjugate. Let $X\in\mathcal B$ label an initial material location and let $t\in[0,T]$. The mappings $\chi_d,\chi_s:[0,T]\times\mathcal B\to\mathcal B$ describe the new material locations of the transported mesoscopic and microscopic structural characteristics initially associated with $X$, respectively. Time and the initial material coordinates are independent variables; the three material coordinates of each image are dependent variables. These are transport mappings, not trajectories of identifiable material particles and not the complete evolution including local structural changes. Assume regular invertible flows with $\chi_i(0,X)=X$ and appropriate boundary conditions. Define the physical configurational velocities by
\[
 V_i(t,\chi_i(t,X))=\partial_t\chi_i(t,X),\qquad i=d,s.
\]
The macroscopic placement may remain fixed. Equal velocities give common transport; different velocities permit relative redistribution.

The relative mapping $\eta(t,X)=\chi_d^{-1}(t,\chi_s(t,X))$ expresses microscopic transport in coordinates moving with the mesoscopic flow. Differentiating $\chi_d(t,\eta(t,X))=\chi_s(t,X)$ gives
\[
 \partial_t\eta=(d_X\chi_d(t,\eta))^{-1}(V_s-V_d)(t,\chi_s(t,X)).
\]
Here $d_X$ denotes the spatial differential of a mapping, not the covariant exterior derivative. This identity requires invertibility and is not asserted at singular limits. For a purely transported scalar, $q(t,\chi_i(t,X))=q(0,X)$ implies $\partial_tq+V_i\cdot\nabla q=0$. Thus the infinitesimal positive-pullback generator is $v_i=-V_i$.

For forms carrying internal indices, ordinary Lie differentiation must be supplemented by internal frame comparison. The contraction $\iota_v$ inserts the vector $v$ into the first argument of a form. The covariant Lie derivative combines contraction and covariant differentiation. In a local frame the ordinary connection variation satisfies $\Lie_v\omega_d=\iota_v\Omega_d+D(\iota_v\omega_d)$; compensating the internal frame change removes the last term. This motivates the following chosen infinitesimal transport operators. They are modeling choices, not consequences of the energy. The separate compensated material generators $v_d,v_s$ act by
\begin{align}
\mathcal T_d v_d&=(\Lie^D_{v_d}e_d,\iota_{v_d}\Omega_d,0,0),\\
\mathcal T_s v_s&=(0,0,\Lie^D_{v_s}T_s,\Lie^D_{v_s}\Omega_s),\qquad
\Lie_v^D=\iota_v D+D\iota_v.
\end{align}
\subsection{Derivation of configurational forces}
The material generators represent active motion of internal structures relative to a fixed reference body, not motion of the body through space. The mesoscopic and microscopic material velocities may differ because the rearrangement processes of the two internal organizations may differ. Their independence means independently selectable generators, not injectivity of the generator maps or dynamical independence. It is a kinematic modeling choice; the energy and rate laws couple them. Under a passive relabeling all fields and reference data transform together, leaving the physical configuration unchanged. Under the restricted active variations used here the nontransported fields and reference data are held fixed. Accordingly the restricted energy can change. This makes the configurational force the energetic driving force for material structural motion, rather than merely a coordinate identity. The physical velocity has the opposite sign to the positive-pullback generator. The force conjugate to physical velocity is likewise $-f_i$, so the configurational power is unchanged. The source conjugates, independent-field energy covectors and configurational forces pair with different variations; a microscopic excitation couple is not the spatial moment of a configurational force. Thus at fixed macroscopic deformation, redistribution can release energy stored in spatially nonuniform internal structures and their interactions. We distinguish configurational motion from macroscopic material motion without assuming their physical independence. Redistribution of internal structures may be accompanied by local material rearrangement, material transport and changes in internal geometry. Configurational motion does not itself imply mass transport; explicit material redistribution would require additional balance laws and constitutive relations.

The configurational forces characterize energetic driving, whereas the resulting motion depends on the constitutive laws governing structural evolution. The distinction between energetic driving and kinetic response is consistent with configurational mechanics and distributed defect evolution \citep{gurtin2000,acharya2001,acharya2004}. For the analytical and computational investigations below, we adopt dissipative mobility laws and neglect structural inertia. A vanishing mobility can then prevent motion even under nonzero driving. This constitutive specialization does not restrict the preceding force derivation or exclude more general dynamical descriptions of coupled material and structural redistribution.

We now derive explicit local expressions for the distinct mesoscopic and microscopic configurational forces. We write the intrinsic energy driving $F=(F_e,F_\omega,F_T,F_\Omega)$ using the same complementary form pairings as the energy differential, with the negative sign included. For any material tangent vector $a$ at a point, the local covector-valued three-forms $f_d,f_s$ are
\begin{align}
f_d(a)={}&(\iota_a T_d)^i\wedge F_{ei}-(\iota_a e_d)^i DF_{ei}
 +\tfrac12(\iota_a\Omega_d)^i{}_j\wedge F_\omega{}^j{}_i,\\
f_s(a)={}&(\iota_a DT_s)^i\wedge F_{Ti}+(\iota_a T_s)^i\wedge DF_{Ti}\notag\\
&+\tfrac12(\iota_a D\Omega_s)^i{}_j\wedge F_\Omega{}^j{}_i
 +\tfrac12(\iota_a\Omega_s)^i{}_j\wedge DF_\Omega{}^j{}_i.
\end{align}
To derive these expressions, we use $\Lie_v^D\phi=\iota_vD\phi+D\iota_v\phi$ and, for a bundle-valued $k$-form $\phi$ with complementary dual $\psi$, apply covariant integration by parts:
\[
\int_{\mathcal B}\langle D\iota_v\phi\wedge\psi\rangle
=(-1)^k\int_{\mathcal B}\langle\iota_v\phi\wedge D\psi\rangle.
\]
Here the angle brackets mean internal contraction and the boundary term vanishes by admissibility. Apply this identity with $k=1$ for the coframe and $k=2$ for the independent microscopic forms; the compensated connection variation already contains no derivative of the generator. Dividing the resulting three-forms by the fixed reference volume gives the ordinary material force covectors used with the mobilities. The sign of the force conjugate to the physical velocity $V_i=-v_i$ is correspondingly $-f_i$, so that the physical configurational power is $\langle -f_i,V_i\rangle=\langle f_i,v_i\rangle$. These formulas include reciprocal contributions through $F$ and through the current covariant derivative. They do not require a separately postulated defect-interaction force.

The energetic question is how much energy changes under an infinitesimal redistribution. Substituting $\delta\mathsf Q=\mathcal T_dv_d+\mathcal T_sv_s$ into $-\delta\Pi=\langle F,\delta\mathsf Q\rangle$ and moving derivatives off the generators by integration by parts yields the force conjugate to each generator. This operation is called the formal adjoint projection.

The configurational driving densities are the adjoint projections $f_i=\mathcal T_i^*F$ with the complementary form pairings defined above and rotational weight $1/2$. The star here denotes the formal transpose under the indicated dual pairings; an operator adjoint requires specified spaces and domains. For example a first-order map from $H^1$ to $L^2$ has a dual transpose from $L^2$ to $H^{-1}$ \citep{adams}. Periodic integration requires matching traces of the paired fields as well as the generators. In particular, they are not extra independent equilibrium equations or independent additions to internal variational power. This restricted variational construction is distinct from the canonical Noether material-stress identity, whose derivation requires specifying a transformation of all fields and material data. This paper retains these two generators; their spatial moments describe rotational driving, without introducing independent rotational configurational generators.

Reinforcement or opposition of signed configurational forces is distinct from enhancement or suppression of intrinsic incompatibility production.

\begin{proposition}[Independent configurational driving]
For smooth fields, fixed reference pairings and admissible compactly supported or periodic generators, the negative energy variation restricted to the two material-generator families is $\langle f_d,v_d\rangle+\langle f_s,v_s\rangle$, where $f_i=\mathcal T_i^*F$. Contributions from an additive energy split add at the current state, without implying superposition of trajectories.
\end{proposition}
\begin{proof}
Insert $\delta\mathsf Q=\mathcal T_d v_d+\mathcal T_s v_s$ in $-\delta\Pi=\langle F,\delta\mathsf Q\rangle$ and integrate derivatives of generators by parts. The boundary terms vanish by hypothesis. Linearity of this operation in $F$ proves the last statement.
\end{proof}

\subsection{Regular stresses, couple stresses and configurational driving of distributed defects}
The regular mechanical fields are basic contributors to the motion of distributed incompatibilities. To identify their contribution without double counting, use the direct mesoscopic stress conjugates $\Sigma_{di},M_d{}^j{}_i$ already defined by the negative signs in the constitutive differential. These are regular two-forms, distinct from the excitation conjugates $H,O,U,V$. In a mechanical specialization with strain and rotational deformation given by $\gamma=\widehat e-e_d$, $\kappa=\widehat\omega-\omega_d$ in a common internal frame, the ordinary positive strain conjugates coincide with these direct stress forms for that energy contribution. The difference of connections is tensorial under simultaneous gauge transformations. The hatted fields are held fixed during the restricted configurational variation. This specialization illustrates the physical interpretation; the following projection of the direct conjugates does not require that particular strain law.

By the covariant Cartan formula and the compensated connection variation, the direct stress contribution to negative energy variation is
\begin{align}
-\delta_v\Pi_{\rm reg}={}&\int_{\mathcal B}\big[(\iota_v T_d)^a\wedge\Sigma_{da}
 +D(\iota_v e_d)^a\wedge\Sigma_{da}
 +\tfrac12(\iota_v\Omega_d)^a{}_b\wedge M_d{}^b{}_a\big].
\end{align}
Here $\delta_v\Pi_{\rm reg}$ denotes the direct stress part of the differential, not necessarily the differential of a separately integrable energy. Integration by parts gives the boundary contribution $\int_{\partial\mathcal B}(\iota_v e_d)^a\Sigma_{da}$ and the bulk covector
\begin{equation}\label{eq:regular-driving}
f_d^{\rm reg}(v)=(\iota_v T_d)^a\wedge\Sigma_{da}
 +\tfrac12(\iota_v\Omega_d)^a{}_b\wedge M_d{}^b{}_a
 -(\iota_v e_d)^a D\Sigma_{da}.
\end{equation}
For compactly supported generators the boundary term vanishes. This is exactly the projection of the direct stress components of $F_e,F_\omega$ in the preceding local formula. The remaining components of those covectors supply the structural excitation contributions; adding the full force to (\ref{eq:regular-driving}) would count the direct stresses twice.

In oriented reference coordinates define $\Sigma_{da}=\sigma_a{}^j\iota_{\partial_j}dV$ and $M_d{}^b{}_a=\mu^b{}_a{}^j\iota_{\partial_j}dV$. The bulk density is
\begin{equation}\label{eq:regular-components}
f_i^{\rm reg}=\sigma_a{}^j T_d^a{}_{ij}+\tfrac12\mu^b{}_a{}^j\Omega_d^a{}_{bij}-e_{di}^a\frac{D\Sigma_{da}}{dV}.
\end{equation}
A nonzero regular stress divergence need not violate coupled equilibrium, since the full coframe variation also contains structural excitation terms.

The final quotient denotes the coefficient of the covariant three-form relative to reference volume. It includes the connection acting on the dual internal index. It cannot in general be set to zero by invoking ordinary mechanical equilibrium: the mechanical balance, body forces, reference geometry and boundary conditions must first be specified. The first two terms are stress--torsion and couple-stress--curvature interactions. Physically, force stress does work against the translational mismatch sampled by a material displacement; couple stress does work against the corresponding rotational mismatch. Both can therefore drive translation of an incompatible region, not only changes of its orientation. All these signs refer to the positive-pullback generator; the force conjugate to physical transport velocity is the negative of this density.

For comparison with classical defect mechanics, set $\alpha^{ak}=\tfrac12\epsilon^{kij}T_d^a{}_{ij}$ in a Cartesian reference chart. The first term becomes $\epsilon_{ijk}\sigma_a{}^j\alpha^{ak}$. A formal line density $\alpha^{ak}=b^a\xi^k\delta_C$ produces the familiar Peach--Koehler contraction (with the stress-index and generator conventions just stated). This is a comparison of the algebraic term, not a singular-limit theorem or a claim that the entire force reduces to that term. A singular pairing requires additional regularity. Likewise $\Theta^a{}_b{}^k=\tfrac12\epsilon^{kij}\Omega_d^a{}_{bij}$ gives the rotational incompatibility contribution $\tfrac12\epsilon_{ijk}\mu^b{}_a{}^j\Theta^a{}_b{}^k$. These regular distributed-field contractions connect the present framework with configurational mechanics and defect transport \citep{eshelby,gurtin2000,lazar2007,lazarmicro,acharya2001,fressengeas2011}; neither contraction alone is claimed as novel.

\paragraph{Resultant configurational forces and couples.} Spatial moments of the bulk configurational force about a reference point give the rotational driving conjugate to rigid spatial generators, with opposite signs for physical velocities. Boundary work and transition regions must be included for localized generators. These moments are not independent local couples; no additional rotational kinetic law is assumed.

\paragraph{Reciprocal mechanical and microscopic driving.} Macroscopic conjugates $\Sigma_c,M_c$ enter the internal variation through the common constitutive energy, not by identifying them with $\Sigma_d,M_d$. On a differentiable stationary mechanical branch with fixed admissible boundary data, the chain-rule term from mechanical variation vanishes. Direct microscopic mechanical driving requires explicit constitutive dependence; indirect driving follows from the mesoscopic geometry entering the microscopic sources. Residual energy can drive redistribution without external loading. The axial benchmark does not isolate externally loaded stress contributions or general rotations.

\subsection{Microscopic configurational driving and source excitation}
The microscopic counterpart of (\ref{eq:regular-components}) is not obtained by substituting three-form sources for mesoscopic two-form incompatibilities. Write $P_a=F_{Ta}$ and $Q^b{}_a=F_\Omega{}^b{}_a$ for the total microscopic excitation driving one-forms (negative energy covectors). These are distinct from the direct conjugates $A,B$ and the source conjugates $U,V$ defined above. Substitution of $DT_s=S+\Omega_s\wedge e_d$ and $D\Omega_s=\R$ into the microscopic projection gives
\begin{align}
 f_s(\partial_i)={}&(\iota_{\partial_i}S^a)\wedge P_a
 +\tfrac12(\iota_{\partial_i}\R^a{}_b)\wedge Q^b{}_a\notag\\
 &+(\iota_{\partial_i}(\Omega_s^a{}_b\wedge e_d^b))\wedge P_a\notag\\
 &+(\iota_{\partial_i}T_s^a)\wedge DP_a
 +\tfrac12(\iota_{\partial_i}\Omega_s^a{}_b)\wedge DQ^b{}_a.
 \label{eq:micro-explicit}
\end{align}
In oriented Cartesian reference coordinates write $S^a=s^a dV$, $\R^a{}_b=r^a{}_b dV$, and $\widetilde\Omega_s^a{}_b{}^j=\tfrac12\epsilon^{jkl}\Omega_s^a{}_{bkl}$. Define $(\operatorname{curl}_D P)_a{}^j=\tfrac12\epsilon^{jkl}(DP_a)_{kl}$ and similarly for $Q$. Dividing (\ref{eq:micro-explicit}) by $dV$ gives
\begin{align}
 f_{si}={}&P_{ai}s^a+\tfrac12 Q^b{}_{ai}r^a{}_b
 +P_{ai}\widetilde\Omega_s^a{}_b{}^j e_{dj}^b\notag\\
 &+T_s^a{}_{ij}(\operatorname{curl}_D P)_a{}^j
 +\tfrac12\Omega_s^a{}_{bij}(\operatorname{curl}_D Q)^b{}_a{}^j.
 \label{eq:micro-components}
\end{align}
Indeed, for a three-form $C=c\,dV$, $(\iota_{\partial_i}C)\wedge P=cP_i dV$; for a two-form $H$, $(\iota_{\partial_i}H)\wedge DP=H_{ij}(\operatorname{curl}_D P)^j dV$. These identities check the contractions and their signs. The positive curl terms follow from integration by parts for a transported two-form, unlike the negative divergence term for a transported coframe. The five terms distinguish source interactions, explicit coupling to the mesoscopic coframe, and spatial variation of excitation. They need not be independently nonzero or independently dissipative. All signs refer to the positive-pullback generator; physical transport has the opposite velocity and conjugate force.

For a quadratic source energy with fixed reference pairings, $U$ and $V$ are proportional to the corresponding source components. The general negative covectors above show that the translational source conjugate contributes to rotational excitation through $e_d^bU_a-e_d^aU_b$. This contribution can be nonzero even when the rotational source vanishes on an open region; other terms can cancel it and mobility can suppress motion.

Direct mechanical dependence on the microscopic fields contributes to $P,Q$ through the same negative energy differential. If an additive mechanical energy is specified, its projected contribution is obtained by using its own $P^{\rm mech},Q^{\rm mech}$ in (\ref{eq:micro-explicit}); the remaining energy supplies the other contributions. Without explicit microscopic mechanical dependence, regular mechanical fields still influence the microscopic projection indirectly through the evolving mesoscopic geometry and common energy. No universal microscopic law in terms of the macroscopic Cauchy stress alone follows. The resultant microscopic configurational couple conjugate to the positive-pullback generator about $X_s$ is $\int_U(X-X_s)\times f_s\,dV$ in a Euclidean reference region with admissible rigid generator and no omitted boundary work; the couple conjugate to physical rotation has the opposite sign. It is not an independent local rotational driving covector. Equations (\ref{eq:regular-components}) and (\ref{eq:micro-components}) thus distinguish the two structural levels without introducing additional kinetic coefficients.

\section{Analysis of configurational evolution}
Local structural changes and spatial redistribution are distinct processes. The former modify the independent coframe, connection and microscopic two-forms at a material location; the latter transport their distributions. We call the first intrinsic evolution and the second configurational evolution. The intrinsic rates $J_d,K_d$ describe local changes of translational and rotational mesoscopic organization, while $J_s,K_s$ describe local changes of the microscopic two-forms. These rates are not themselves rates of incompatibility generation. Such rates follow by differentiating the derived characteristics. Energy dissipation does not require every incompatibility measure to decrease.
With $Q=(e_d,\omega_d,T_s,\Omega_s)$, write the internal potential as $\Pi(Q)$ at fixed mechanical data (or after a justified quasistatic elimination). Its differential acts on admissible tangent variations. We hold the compatible primary fields fixed in the derivation below; quasistatic elimination is an alternative only when the mechanical problem and its differentiable equilibrium branch have been established. In the eight-field computations the macroscopic data are fixed and the load contribution is omitted, not computed by solving a separate mechanical boundary-value problem. In the fixed reference duality, $F=-d\Pi_Q$ and $\langle f_i,v_i\rangle=-d\Pi_Q[\mathcal T_i v_i]$. The generators are material vector fields, and the covariant Lie derivative uses the mesoscopic connection on bundle-valued forms. The compensated connection variation follows from $\mathcal L_v\omega=\iota_v\Omega+D(\iota_v\omega)$ in a local frame, subtracting the infinitesimal gauge term. For symmetric nonnegative intrinsic and configurational mobilities $\mathcal M_Q,\mathcal L_d,\mathcal L_s$, respectively mapping the corresponding dual spaces to rates, the diagonal dissipative specialization is
\begin{equation}
\dot Q=-\mathcal K_Q d\Pi_Q,\qquad
\mathcal K_Q=\mathcal M_Q+\mathcal T_d\mathcal L_d\mathcal T_d^*+\mathcal T_s\mathcal L_s\mathcal T_s^*.
\end{equation}
The energy rate is $-\langle d\Pi_Q,\mathcal K_Qd\Pi_Q\rangle\leq0$ for smooth solutions and zero external power. The operators describe constitutive material mobilities, not a uniquely determined geometry or an independently prescribed transport velocity. Intrinsic evolution can generate incompatibility, whereas configurational transport reorganizes the structural fields; their reciprocal dependence occurs through the energy and the current material geometry. This operator representation is formal on the full configuration space unless domains and mapping properties are specified. The finite-dimensional spectral results below use ordinary inner-product realizations or exact Fourier blocks.

In a fixed temporal gauge the rate decomposition is
\begin{align}
\dot e_d&=J_d+\Lie^D_{v_d}e_d,&\dot\omega_d&=K_d+\iota_{v_d}\Omega_d,\\
\dot T_s&=J_s+\Lie^D_{v_s}T_s,&\dot\Omega_s&=K_s+\Lie^D_{v_s}\Omega_s.
\end{align}
The intrinsic rates and configurational generators must be selected by a kinetic law; the decomposition is not unique. In particular the physical velocity in a conventional advection law is $-v_i$. The exact mesoscopic identities are
\begin{align}
\dot T_d&=DJ_d+K_d\wedge e_d+\Lie^D_{v_d}T_d,\\
\dot\Omega_d&=DK_d+\Lie^D_{v_d}\Omega_d.
\end{align}
Write $V_{\rm rel}=v_d-v_s=V_s-V_d$. The relative microscopic source equations are derived below.

\begin{proposition}[Compatibility preservation]
Assume regular solutions in the fixed temporal gauge and $J_d=K_d=0$, with a domain-preserving flow (or compatible inflow data). A sufficient velocity condition is $V_d\in L^1(0,T;W^{1,\infty})$ with regular connection coefficients. If $T_d=\Omega_d=0$ initially, both remain zero for the duration of the smooth configurational flow.
\end{proposition}
\begin{proof}
The mesoscopic rate identities reduce to homogeneous covariant Lie transport of the two strengths. Along the smooth material flow these equations reduce to homogeneous linear equations on form components, including internal parallel transport. Zero initial data give zero strengths. The result does not require the microscopic sources to vanish.
\end{proof}

\subsection{Direct and indirect configurational effects}
For the diagonal dissipative closure $v_i=L_i f_i$ with positive mobility, the physical axial velocities are $V_i=-L_i f_i$. Local compression requires $V_i'<0$, not merely a nonzero force. Local relative motion is measured by $V_s-V_d=L_d f_d-L_s f_s$. The mesoscopic force acts directly through its Lie transport terms. The microscopic force acts through the transported microscopic fields, which change $S,\R$, and therefore the mesoscopic intrinsic energy covectors. This indirect pathway can modify production even when the direct mesoscopic transport contribution is small. Neither the sign nor the magnitude of this change follows from force magnitude alone; the mobility, spatial force gradients and coupled intrinsic rates all matter.
\subsection{Configurational motion and microscopically induced structural evolution}
From the local projections in Section 4, we find that the two driving covectors have different physical origins. Their distinct resultant moments likewise need not coincide.

Retain the sign convention $V_{\rm rel}=v_d-v_s$ of the preceding rate identities, so that $V_{\rm rel}=V_s-V_d$ is the physical relative velocity. With diagonal mobilities it is $V_{\rm rel}=\mathcal L_d f_d-\mathcal L_s f_s$. Equal mobilities do not imply equal velocities. A positive semidefinite block mobility could additionally couple the two velocities directly, but is not required for energetic coupling and is not adopted here.

Define the rate relative to mesoscopic transport on bundle-valued forms by $\mathcal D_d=\partial_t-\Lie^D_{v_d}$ in the fixed temporal gauge. Linearity gives
\begin{align}
\mathcal D_d T_s&=J_s-\Lie_{V_{\rm rel}}^D T_s, &
\mathcal D_d\Omega_s&=K_s-\Lie_{V_{\rm rel}}^D\Omega_s.
\end{align}
\begin{proposition}[Relative microscopic source evolution]
For smooth admissible fields in the fixed temporal gauge, with the intrinsic and configurational rates defined above, the microscopic sources satisfy
\begin{align}
\mathcal D_d S={}&DJ_s-K_s\wedge e_d+K_d\wedge T_s-\Omega_s\wedge J_d\notag\\
&-D\Lie_{V_{\rm rel}}^D T_s+(\Lie_{V_{\rm rel}}^D\Omega_s)\wedge e_d,\label{eq:relativeS}\\
\mathcal D_d \R={}&DK_s+[K_d,\Omega_s]-D\Lie_{V_{\rm rel}}^D\Omega_s.\label{eq:relativeR}
\end{align}
\end{proposition}
\begin{proof}
Differentiating the source definitions gives $\dot S=D\dot T_s+\dot\omega_d\wedge T_s-\dot\Omega_s\wedge e_d-\Omega_s\wedge\dot e_d$ and $\dot \R=D\dot\Omega_s+[\dot\omega_d,\Omega_s]$. The common compensated transport of all four fields induces precisely $\Lie^D_{v_d}$ on the sources, by covariance under a common pullback and internal gauge transformation. Subtracting this common contribution gives (\ref{eq:relativeS})--(\ref{eq:relativeR}). Equivalently, these identities follow from the preceding microscopic rate equations using $[\Lie_{V_{\rm rel}}^D,D]\phi=[\iota_{V_{\rm rel}}\Omega_d,\phi]$ for adjoint-valued forms (and the corresponding representation action for vector-valued forms). No independent source transport law is imposed.
\end{proof}

The identities distinguish intrinsic microscopic excitation, intrinsic mesoscopic excitation, and relative configurational transport. In particular, if $J_s=K_s=0$ and $V_{\rm rel}=0$, then
\begin{equation}
\mathcal D_d S=K_d\wedge T_s-\Omega_s\wedge J_d,\qquad
\mathcal D_d \R=[K_d,\Omega_s].
\end{equation}
Even initially vanishing microscopic sources can acquire nonzero rates through these terms if the independent microscopic two-forms are nonzero. This is not creation from identically absent microscopic fields. If all intrinsic rates and relative velocity vanish, the sources undergo common covariant transport only.

Equal physical configurational velocities remove relative transport but do not suppress intrinsic structural modification. If both intrinsic rates and both velocities vanish, the internal configuration is stationary. In contrast, microscopic transport may change the mesoscopic energy covectors and hence the intrinsic mesoscopic rates; compatibility preservation by pure mesoscopic transport does not exclude this indirect generation of incompatibilities. When all intrinsic rates vanish and $\Omega_d=\R=0$ initially, regular transport preserves these rotational closures, whereas relative motion can change $S$ through its dependence on the coframe.

\section{Spatial redistribution of material microstructure}
\subsection{Translation, compression and dispersion}
For a regular mesoscopic flow, the local volume Jacobian $J_\chi$ defined by $\chi_d^*dV=J_\chi dV$ satisfies $\partial_tJ_\chi=J_\chi(\operatorname{div}V_d)\circ\chi_d$. Negative divergence contracts local flow volumes; positive divergence expands them. Volume contraction does not imply contraction in every direction or an increase in incompatibility degree.

\subsection{Diagnostics and transport criteria for microstructure}
Two questions must be distinguished. First, the mesoscopic incompatible region itself may translate, expand, contract, flatten, divide or merge through transport and intrinsic production. Second, the microscopic organization may redistribute relative to that region: it may remain predominantly interior, accumulate near its boundary, or develop exterior enrichment surrounding it. The last possibility means a surrounding organization, not merely outward dispersion. Independent microscopic two-forms and their derived nonclosure three-forms need not have the same spatial distributions.

Norms of structural forms use the fixed reference and internal metrics. Squared norms measure nonnegative incompatibility degrees, not signed content; combined measures require specified weights and dimensional normalization. For a selected squared mesoscopic measure $\rho_d$, set $\mathcal D_d(t)=\{\rho_d\ge c(t)\}$ with $c(t)=\alpha\max\rho_d$, $0<\alpha<1$, when the maximum is positive. On a regular boundary $\Gamma_d$ with outward normal $N$ and differentiable threshold, its normal velocity satisfies
\[
 V_\Gamma\cdot N=\frac{\dot c-\partial_t\rho_d}{\nabla\rho_d\cdot N}.
\]
The formula applies only while the level set is regular, not at mergers or splitting. A decreasing maximum can lower the relative threshold and enlarge the selected region even when the degree decreases pointwise. Absolute measures and spatial widths should therefore supplement relative-threshold diagnostics. It need not equal $V_d\cdot N$: intrinsic production and changes of the threshold alter the domain even without transport. For a scalar density $n_s$ satisfying $\partial_t n_s+\operatorname{div}(n_sV_s)=r_s$, where $r_s$ is its production rate, Reynolds transport gives $\frac{d}{dt}\int_{\mathcal D_d(t)}n_s\,dV=\int_{\mathcal D_d(t)}r_s\,dV-\int_{\partial\mathcal D_d(t)}n_s(V_s-V_\Gamma)\cdot N\,dA$. For a region transported by $V_d$, replace $V_\Gamma$ by $V_d$. A general form norm need not satisfy this scalar balance. An outward relative flux does not imply outward absolute microscopic motion: a contracting mesoscopic region may retreat faster than the microscopic material. A negative divergence of a configurational velocity contracts flow volumes, but does not by itself imply increasing incompatibility degree. This distinction is essential when interpreting the following diagnostics.
Let $z\geq0$ be a chosen scalar incompatibility degree density relative to a fixed reference volume, with $\int z>0$. Its definition must depend on the particular form and diagnostic; a norm of a differential form is not automatically a conserved density. In an axial reduction define
\begin{equation}
 \mathfrak{m}_z=\int z\,dZ,\qquad \bar Z=\mathfrak{m}_z^{-1}\int Zz\,dZ,\qquad \delta^2=\mathfrak{m}_z^{-1}\int (Z-\bar Z)^2z\,dZ.
\end{equation}
Suppose specifically that $z_t+(zu)'=q$ with zero boundary flux. Then differentiation and integration by parts give
\begin{align}
\frac{d\delta^2}{dt}&=\frac{2}{\mathfrak{m}_z}\int(Z-\bar Z)uz\,dZ+\frac{1}{\mathfrak{m}_z}\int[(Z-\bar Z)^2-\delta^2]q\,dZ.
\end{align}
The first contribution measures transport; the second measures production or depletion. When $q=0$, symmetrizing the transport integral in two spatial variables bounds the width rate using the one-sided slope of the velocity.
A uniformly negative one-sided slope $-\kappa$ gives $\delta(t)\leq\delta(0)e^{-\kappa t}$, whereas a uniformly positive slope gives the opposite lower bound, for as long as the hypotheses hold. Neither condition is prescribed in the coupled theory. A width increase indicates dispersion and a decrease indicates concentration in the chosen direction. Equal widths do not establish stationarity. In multiple dimensions the covariance matrix in a fixed material chart generalizes this diagnostic, but comparison of internal orientations requires parallel transport. These scalar diagnostics supplement, rather than replace, the exact form evolution. In particular, the squared coefficient of an advected axial two-form is not generally a conserved scalar density: its evolution includes the corresponding local stretching factor. On a periodic interval a Euclidean-coordinate moment requires an appropriate unwrapped domain or a circular diagnostic.

\section{Reduced axial model}\label{sec:eight}
\subsection{Eight independent scalar components}
Consider a specimen with material coordinates $(X,Y,Z)$, where $Z$ is axial. We restrict the spatial dependence of the scalar coefficients to $Z$, while retaining three-dimensional form components. The independent variables are $t,Z$; the eight scalar coefficients are dependent fields. This is a selected class of three-dimensional structural configurations, not a one-dimensional material body.

A restriction identifying transverse and axial coefficients is not closed under nonuniform axial configurational generators. Accordingly, write
\begin{align}
e_d^1&=dX,\quad e_d^2=dY,\quad e_d^3=m\,dZ+b\,dX,\quad \omega_d^{31}=w\,dX,\\
T_s^1&=p\,dX\wedge dY+n\,dY\wedge dZ,\\
\Omega_s^{13}&=r\,dY\wedge dZ,\quad
\Omega_s^{23}=q\,dX\wedge dY+j\,dY\wedge dZ.
\end{align}
Skew partners are understood and other components vanish. All eight scalar fields depend on $Z,t$. The coframe requires $m>0$, since $e_d^1\wedge e_d^2\wedge e_d^3=m\,dV$ must remain nondegenerate and orientation preserving. The independent structural fields are $\mathbf u_d=(b,w,m)$ (shear-type coframe distortion, connection component in the $31$ sector, axial coframe distortion) and $\mathbf u_s=(p,n,q,j,r)$ (two translational two-form coefficients in the internal direction 1, two rotational two-form coefficients in sector 23 and one in sector 13). The $p,q$ coefficients multiply the transverse $XY$ area form; $n,j,r$ multiply the axial $YZ$ area form. These are differential-form components, not locations of singular carriers or phenomenological order parameters. The strengths are
\begin{align}
T_d^1&=mw\,dZ\wedge dX,\quad T_d^3=b'\,dZ\wedge dX,\quad
\Omega_d^{31}=w'\,dZ\wedge dX,\\
S^1&=A\,dV,\quad S^2=-G\,dV,\quad S^3=H\,dV,\\
\R^{23}&=q'\,dV,\quad \R^{12}=J\,dV,\\
A&=p'-rb,\quad G=qm+jb,\quad H=r+wn,\quad J=wj.
\end{align}
The coefficient $b$ describes shear-like coframe organization, $m$ axial organization, and $w$ rotational comparison along the transverse direction, not macroscopic strain or rotation. The internal index or rotation plane of a microscopic characteristic is distinct from the orientation of the material surface on which it is measured. In $A=p'-rb$, the first term is a spatial variation of a microscopic characteristic and the second couples a microscopic rotation characteristic to the mesoscopic coframe. Likewise $H=r+wn$ couples the connection to a microscopic translational characteristic.

The constraints $m=1,n=p,j=q$ yield a five-field restriction, but need not persist. For axial generators $v_i=\nu_i\partial_Z$ the compensated variations are
\begin{align}
\delta_d(b,w,m)&=(\nu_db',\nu_dw',(\nu_dm)'),\\
\delta_s(p,n,q,j,r)&=(\nu_sp',(\nu_sn)',\nu_sq',(\nu_sj)',(\nu_sr)').
\end{align}
The five-field constraints are not generally preserved by nonuniform generators. The covariant compensation contributes no additional internal rotation since $\iota_{v_i}\omega_d=0$.

\subsection{Constitutive specialization and energy covectors}
Use fixed reference area and metric, one component per skew pair, zero macroscopic load, and the energy $\Pi=\int_0^LW\,dZ$, with
\begin{align}
W_d&=\tfrac a2(b'^2+m^2w^2)+\tfrac B4b'^4+\tfrac c2w'^2+\tfrac{k_m}2(m-1)^2,\\
W_s&=\tfrac h2(A^2+G^2+H^2)+\tfrac\ell2(q'^2+J^2)+\tfrac{k_0}2(r^2+q^2+j^2),\\ W&=W_d+W_s.
\end{align}
The terms with $a$ penalize translational incompatibility coefficients $b',mw$; $c$ penalizes rotational incompatibility $w'$. The quartic term with $B$ adds nonlinear resistance to large shear-related incompatibility and is a constitutive choice. The coefficient $h$ weights microscopic translational sources and $\ell$ rotational sources. The term with $k_m$ penalizes departure from the natural axial coframe coefficient $m=1$, while $k_0$ penalizes the selected independent microscopic rotational characteristics. These effective coefficients require separate calibration; assigning common coefficients to several components is a simplifying assumption. In particular, the energy term $h(p'-rb)^2/2$ contributes $hrA$ to $F_b$ and $hbA$ to $F_r$. These are intrinsic energetic contributions from the same energy, not separately postulated configurational forces. Nonnegative energy terms do not imply convexity in the independent fields, motivating the later stability investigation.

The positive $k_m$ is an axial coframe stiffness; no independent mixed coupling coefficient is introduced. The selected energy has no direct stiffness for $n$ and no separate zeroth-order stiffness for $p$; it is noncoercive in those components. It is a specialization, not a unique constitutive law. With $F_u=-\delta\Pi/\delta u$,
\begin{align}
F_b&=(ab'+Bb'^3)'+hrA-hjG,\\
F_w&=cw''-am^2w-hnH-\ell jJ,\\
F_m&=-amw^2-k_m(m-1)-hqG.
\end{align}
The five microscopic covectors are given in Appendix~\ref{app:axialcovectors}. The adjoint projection, with periodic conditions or vanishing boundary terms, gives
\begin{align}
f_d&=F_bb'+F_ww'-mF_m',\\
f_s&=F_pp'+F_qq'-nF_n'-jF_j'-rF_r'.
\end{align}
Thus the microscopically induced mesoscopic configurational driving is
\begin{equation}
f_d^{(s)}=(hrA-hjG)b'-(hnH+\ell jJ)w'+hm(qG)'.
\end{equation}
At $b=w=0,m=1$, $f_d^{(s)}=h(q^2)'$, despite initial mesoscopic compatibility. It can redistribute a compatible coframe without generating strengths. Intrinsic rates are needed for their generation.

The axial configurational generators follow from the form components: $b,w,p,q$ have transverse factors and their coefficients vary by $\nu u'$, whereas $m,n,j,r$ have axial factors and vary by $(\nu u)'$. Pairing these variations with $F_u$ and integrating the latter terms by parts yields the displayed $f_d,f_s$. The distinction explains why the two kinds of coefficients need not have the same transport equation.
\subsection{Dissipative kinetics and analytical controls}
The force determines energetic driving but not the rate of motion. For slow resistance-dominated redistribution we neglect configurational inertia and assume linear resistance $\eta_i\nu_i=f_i$, with $\eta_i>0$. Thus $L_i=1/\eta_i$ and $\nu_i=L_i f_i$; zero mobility is a limiting control. This diagonal closure is a constitutive specialization, not a consequence of the energy alone. A symmetric positive semidefinite matrix of mobilities would allow additional kinetic coupling while preserving dissipation; we do not analyze that generalization here. The physical velocity is $-\nu_i$. Set $\nu_i=L_i f_i$ and add the corresponding configurational variations to $u_t=M_uF_u$ for all fields except $m$, for which the intrinsic rate is $M_m m^2 F_m$. Mobilities are spatially constant and nonnegative in this axial specialization; a zero mobility defines a control. This is a diagonal rate-potential specialization. Under the positive-pullback convention the physical transport velocity is $-\nu_i$. For $m$ the equation is $m_t-\nu_dm'=m(\nu_d'+M_m mF_m)$; along regular characteristics, positive initial $m$ stays positive. At fixed external conditions and zero boundary power,
\begin{equation}
\frac{d\Pi}{dt}=-\int_0^L\left[\sum_{u\ne m}M_u F_u^2+M_m m^2F_m^2+L_df_d^2+L_sf_s^2\right]dZ.
\end{equation}
This identity does not establish global smooth existence. At $b=w=0$, pure mesoscopic configurational evolution keeps both zero and preserves compatibility even if $m$ varies. With $r=q=j=0,b=w=0,m=1$, the purely microscopic translational family is a consistent invariant restriction in all five kinetic regimes (without asserting uniqueness of unrestricted solutions): $p_t=M_ph p''+\nu_sp'$, $n_t=(\nu_sn)'$, $\nu_s=L_shp''p'$. It has $S^1=p' dV$. For periodic boundary data a constant $p$ gives a source-free zero-energy equilibrium for arbitrary regular $n$. Its second variation is nonnegative because the energy is a sum of nonnegative squares vanishing at equilibrium. The linearized rate operator there is the negative product of a symmetric positive semidefinite mobility operator and the energy Hessian; on a finite-dimensional energy-consistent discretization it has no strictly positive real eigenvalue (null modes are possible). This is not strict asymptotic stability or a continuum spectral theorem.

A time-dependent source-bearing base is not generally an equilibrium. Direct excitation must be distinguished from equilibrium instability, examined below.

\begin{proposition}[Energy dissipation and coframe admissibility]
Under the stated diagonal intrinsic and configurational closure, smooth periodic solutions satisfy the energy dissipation identity above. If $m(0)>0$, regularity of the flow and boundedness of the coefficient in the characteristic equation preserve $m>0$.
\end{proposition}
\begin{proof}
Pair each field rate with $-F_u$ and apply the adjoint projection to the transport terms. This gives the negative sum of the intrinsic and configurational quadratic dissipations. Along the velocity $-\nu_d$, the coframe component solves $\dot m=m(\nu_d'+M_m m F_m)$; integration yields a positive exponential times its initial value. In particular $\inf m(t)\geq\inf m(0)\exp[-\int_0^t\|\nu_d\prime+M_m mF_m\|_\infty d\tau]$. Neither argument establishes existence of smooth solutions for arbitrary time.
\end{proof}
\begin{proposition}[Microscopically induced generation]
At the natural initial mesoscopic state, with spatially constant intrinsic mobilities, the intrinsic rates produce
\begin{align}
\partial_t T_d^1&=-M_whnr\,dZ\wedge dX,\\
\partial_t T_d^3&=M_bh(rp'-jq)'\,dZ\wedge dX,\\
\partial_t\Omega_d^{31}&=-M_wh(nr)'\,dZ\wedge dX.
\end{align}
For $M_w>0$ and nonzero spatially localized, nonconstant $nr$, the connection-induced torsion and curvature can be generated simultaneously; for an approximately constant interior profile, curvature production is concentrated near transition layers.
\end{proposition}
\begin{proof}
Evaluate the energy covectors at $b=w=0,m=1$. The intrinsic connection rate is $-M_whnr$ and the coframe shear rate is $M_bh(rp'-jq)$. The configurational terms in $b_t,w_t$ vanish at that state. Differentiation of the derived strengths proves the identities. The signed integral of the curvature coefficient production is zero on a periodic interval; this does not imply zero squared curvature production. The assertion about transition layers is a property of the initial derivatives, not a guarantee of persistent enclosing geometry.
\end{proof}
\subsection{Microscopically induced mesoscopic configurational motion}
For the eight-field energy defined above, the natural mesoscopic state $b=w=0,m=1$ gives $f_d=h(q^2)'$. On a whole-line axial chart take a Gaussian initial coefficient $q=q_0\exp[-(Z-Z_c)^2/(2\delta^2)]$. The induced velocity is
\begin{equation}
 V_d=\frac{2L_dhq_0^2}{\delta^2}(Z-Z_c)e^{-(Z-Z_c)^2/\delta^2}.
\end{equation}
Its derivative changes sign at $|Z-Z_c|=\delta/\sqrt2$: central expansion and peripheral compression coexist. This initial tendency is derived from the energy, rather than from an assumed force profile. Pure transport still preserves mesoscopic compatibility. The Gaussian is illustrative and not the periodic numerical initial data.

A decrease in total energy does not require a decrease in every incompatibility measure. Direct excitation need not require a critical equilibrium or negative Hessian.
\section{Structural instability and configurational evolution}\label{sec:spectral}
\subsection{Energetic instability and accessible structural directions}
At a critical point $Q_*$ of the energy on the admissible configuration space, the linearization of the geometrically structured gradient evolution is $\dot\xi=-\mathcal K_*\mathcal H_*\xi$, where $\mathcal H_*=d^2\Pi_{Q_*}$. The derivative of the mobility does not enter because $d\Pi_{Q_*}=0$. The Hessian at a critical point is independent of the local chart used to compute it. The following finite-dimensional statement applies also to invariant finite-dimensional mode spaces of the linearized equations.
Energetic instability alone does not establish dynamical instability: mobility must permit motion in an energetically unfavorable direction.
\begin{theorem}[Accessible energetic instability]
Let $H=H^*$ and $K=K^*\geq0$ on a finite-dimensional real inner-product space. Set $A=-KH$ and $U=\operatorname{Ran}K$. The nonzero spectrum of $A$ is real, and the number of its positive eigenvalues, counted with algebraic multiplicity, equals the negative inertia of the quadratic form of $H$ restricted to $U$ (the number of negative eigenvalues of its orthogonal compression, counted with multiplicity). If $K>0$, this is the negative inertia of $H$ on the whole space.
\end{theorem}
\begin{proof}
In the orthogonal decomposition $U\oplus\ker K$, write $K=\operatorname{diag}(K_U,0)$, with $K_U>0$. Then $A$ is block upper triangular with diagonal blocks $-K_UH_{UU}$ and zero. The former is similar to the symmetric matrix $-K_U^{1/2}H_{UU}K_U^{1/2}$. Sylvester's law of inertia proves the claim. If $U=0$ the conclusion is immediate. Zero eigenvalues can have Jordan chains when $K$ is singular; absence of positive eigenvalues is not a claim of boundedness or asymptotic stability.
\end{proof}
In particular, positive intrinsic mobility makes all directions accessible. Adding positive semidefinite configurational mobility at the same energy critical point cannot change the negative inertia, although it may change growth rates and eigendirections. If intrinsic mobility is suppressed, a negative direction outside the accessible space need not be dynamically unstable. This theorem makes no assertion about the spectrum of an arbitrary unbounded operator on the full configuration space.
\subsection{Microscopic sources in mesoscopic microstructure}
Use the eight-field energy of Section~\ref{sec:eight} with positive coefficients and spatially constant mobilities. On an axial interval of length $L$, impose periodic fields except $p$, which satisfies $p(Z+L)=p(Z)+gL$ with periodic perturbations. This is an affine-periodic scalar coefficient on the covering interval, or a maintained jump across a cut, not an ordinary globally periodic two-form on a torus. The imposed difference models a maintained contrast of microscopic material organization across the cut, not an internally generated source in a freely relaxing closed specimen. The energy and its driving coefficients are periodic because only $p'$ occurs. Periodic generators preserve the imposed jump. This boundary specialization is distinct from the periodic localized numerical benchmark. The state
\begin{equation}
 b=w=r=q=j=0,\quad m=1,\quad p=gZ+p_0,\quad n=n_0
\end{equation}
is an exact equilibrium: all eight $F_u$ and both configurational forces vanish. Its mesoscopic strengths vanish while $S^1=g\,dV$. The maintained source is distributed, not a spatially localized equilibrium. No change of material coefficients is required.

Write perturbations of $(b,w,m,p,n,q,j,r)$ as $(\beta,\zeta,\mu,P,N,Q,I,R_0)$. The Hessian quadratic form (twice the coefficient of the quadratic energy expansion) is
\begin{align}
\delta^2\Pi={}&\int_0^L\big[a\beta'^2+c\zeta'^2+a\zeta^2+k_m\mu^2+hP'^2\notag\\
&+(h+k_0)Q^2+\ell Q'^2+k_0 I^2+h(R_0+n_0\zeta)^2+k_0R_0^2-2hg\beta R_0\big]dZ.
\end{align}
The $N$ direction is neutral at quadratic order. In particular, the coupling $-2hg\beta R_0$ may destabilize a compatible mesoscopic configuration. It is generated by the microscopic source term $(p'-rb)^2$, not added as an independent mixed coefficient.

\subsection{Full mode decomposition and the constant mode}
For $k=2\pi l/L$, $l\in\mathbb Z$, Fourier perturbations diagonalize the constant-coefficient linearization. Real sine and cosine blocks are equivalent for the $(\beta,\zeta,R_0)$ sector. The Hessian in this sector is
\begin{equation}
H(k)=\begin{pmatrix}ak^2&0&-hg\\0&a+ck^2+hn_0^2&hn_0\\-hg&hn_0&h+k_0\end{pmatrix}.
\end{equation}
For the remaining variables $(\mu,P,N,Q,I)$ the Hessian is diagonal with entries $(k_m,hk^2,0,h+k_0+\ell k^2,k_0)$. At the base state the mesoscopic transport map acts only on $m$ by $\nu_d'$, and the microscopic map acts only on $(p,n)$ by $(g\nu_s,n_0\nu_s')$. Consequently configurational mobility adds $L_d k^2$ to the $m$ mobility and adds the positive semidefinite rank-at-most-one matrix $L_s t_k t_k^*$ to the $(P,N)$ mobility, where $t_k=(g,ikn_0)^T$. It vanishes on the $(\beta,\zeta,R_0)$ sector. All remaining mobility entries are the prescribed intrinsic mobilities, with $m^2=1$ at equilibrium. Thus the full linearization splits into the three-field sector and nonnegative-Hessian sectors, and pure configurational transport has no positive growth eigenvalue here. These are exact Fourier statements about the linearized reduced equations; no assertion of nonlinear well-posedness follows.
\begin{theorem}[Mode-specific instability of a source-bearing equilibrium]
Assume positive constitutive coefficients, strictly positive intrinsic mobilities and nonnegative configurational mobilities. For $k\ne0$ the three-field sector has exactly one positive growth eigenvalue if $|g|>g_{\rm cr}(k)$, none if $|g|<g_{\rm cr}(k)$, and exactly one zero and two strictly negative growth eigenvalues at equality, where
\begin{equation}\label{eq:sourcecritical}
g_{\rm cr}(k)=\frac{\sqrt{a}\,|k|}{h}\sqrt{h+k_0-\frac{h^2n_0^2}{a+ck^2+hn_0^2}}.
\end{equation}
For $k=0$ and $g\ne0$ the same sector has exactly one positive growth eigenvalue. For $g=0$ all mode Hessians are nonnegative. The thresholds are independent of the two configurational mobilities at this equilibrium.
\end{theorem}
\begin{proof}
The $(\zeta,R_0)$ principal block is positive definite because its determinant is $(a+ck^2)(h+k_0)+hk_0n_0^2>0$. Eliminating it by congruence leaves the scalar Schur complement $ak^2-h^2g^2/[h+k_0-h^2n_0^2/(a+ck^2+hn_0^2)]$. Its sign proves the inertia statements, including the constant mode. The accessible instability theorem and the transport block calculation establish the dynamical conclusions.
\end{proof}
For nonzero modes $g_{\rm cr}(k)$ increases strictly with $|k|$ since the bracket is positive and nondecreasing. Thus the first nonzero frequency has the lowest nonzero-mode threshold. On the unrestricted periodic perturbation space the constant shear mode already destabilizes any $g\ne0$: the energy contains no direct penalty for constant $b$. A constant coframe shear changes the local material metric even though it produces no shear torsion by itself. A material whose compatible mesoscopic shear is elastically penalized would require a different constitutive energy and a new stability calculation; such a term is not inserted merely to remove the constant mode. One may study zero-mean perturbations at the linear level to isolate spatially varying instabilities. This restriction is invariant for the constant-coefficient linearization but is not asserted to be invariant under the nonlinear kinetics. A physical mean-shear constraint would require a constrained variational closure, and different boundary conditions would require a separate spectral analysis. A reflection-invariant specialization excluding the constant mode is documented in the supplementary research notes.

A spatially homogeneous nonlinear family has vanishing configurational generators and can exhibit intrinsic Lyapunov instability (supplementary research notes). This is not spatial localization.

\subsection{Physical interpretation}
At the equilibrium the first variations of mesoscopic strengths are $\delta T_d^1=\zeta\,dZ\wedge dX$, $\delta T_d^3=\beta'\,dZ\wedge dX$, and $\delta\Omega_d^{31}=\zeta'\,dZ\wedge dX$. In a growing mode with $g\ne0$, the shear and rotational microscopic amplitudes are nonzero. If $n_0\ne0$, the connection amplitude is also nonzero, as follows from the second row of the eigenvalue equation. Hence a nonzero-frequency instability generates both translational and rotational mesoscopic incompatibilities when $n_0\ne0$. If $n_0=0$, the connection decouples and the growing mode generates shear torsion but no linear curvature. The constant growing mode generates connection-induced torsion only if $n_0\ne0$; if $n_0=0$ it is a uniform shear and microscopic rearrangement with no mesoscopic strength at linear order. Thus instability does not automatically imply spatial localization or new domains.

The magnitude of the transverse microscopic coefficient lowers the nonzero-mode threshold. Configurational mobilities do not initiate the growing three-field mode at this equilibrium, but can influence later nonlinear redistribution and intrinsic production.

The analysis is mode-specific and exact for the stated linearized axial model. It does not prove nonlinear instability in a chosen infinite-dimensional topology, existence of the full nonlinear flow, or persistent enclosure. The material interpretation is the onset of structural rearrangement of a cohesive material, not fracture.

\section{Well-posedness of the linearized configurational evolution}
Hadamard well-posedness means existence, uniqueness and continuous dependence on the prescribed data in specified spaces and on a specified time interval. For material evolution, preservation of coframe admissibility is an additional physical requirement. Neither energy dissipation nor the absence of arbitrarily large positive eigenvalues suffices to prove well-posedness. An unstable equilibrium may belong to a well-posed evolution; conversely, nonnormal coupling can cause loss of continuous dependence even when every high-frequency eigenvalue is nonpositive. We demonstrate this distinction for the complete linearized axial realization at the maintained-source equilibrium above, with periodic perturbations of the affine-periodic base. No nonlinear existence result is inferred.

Using the standard Sobolev scale \citep{adams,taylor}, let $H^s_{\rm per}$ denote the periodic Sobolev space on the axial interval, with squared norm $\sum_k(1+k^2)^s|\widehat u(k)|^2$ (an immaterial Fourier normalization is suppressed). Assume constant strictly positive intrinsic mobilities and nonnegative constant configurational mobilities. The three-field block has positive definite Hessian for sufficiently large $|k|$ because
\begin{equation}
 g_{\rm cr}(k)\sim \frac{\sqrt{a(h+k_0)}}{h}|k|.
\end{equation}
Its generator is similar, by a \emph{frequency-independent} positive diagonal intrinsic mobility square root, to a symmetric matrix. The positive growth rates are therefore uniformly bounded over all frequencies. The $m,q,j$ blocks are scalar dissipative blocks. It remains necessary to examine the neutral $n$ component and its coupling to $p$.

Put $\alpha=M_p+L_sg^2>0$ and $\gamma=L_s n_0g$. Direct linearization of the microscopic generator gives $\nu_s=L_sghP''$ and hence
\begin{equation}\label{eq:linearPN}
 P_t=h\alpha P'',\qquad N_t=h\gamma P'''.
\end{equation}
Thus, for each frequency,
\begin{align}
 \widehat P(k,t)&=e^{-h\alpha k^2t}\widehat P(k,0),\\
 \widehat N(k,t)&=\widehat N(k,0)+\frac{\gamma}{\alpha}ik
 (e^{-h\alpha k^2t}-1)\widehat P(k,0).
\end{align}
The constant mode satisfies these formulas as well. The neutral component receives a spatial derivative of the change of the diffusing component, not an exponentially growing high-frequency eigenmode.
In physical space the exact relation is $N(t)=N(0)+(\gamma/\alpha)(P_Z(t)-P_Z(0))$. The Sobolev norm measures spatial variation as well as amplitude: one derivative maps $H^s$ continuously into $H^{s-1}$. Hence the coupling naturally transfers one derivative from $P$ to $N$. In particular $\|N(t)\|_{H^{s-1}}\leq\|N(0)\|_{H^{s-1}}+|\gamma/\alpha|\|P(0)\|_{H^s}$. This is a property of two particular microscopic components, not a universal regularity hierarchy between structural levels. Smooth data are included; failure of equal-order Sobolev continuity does not imply failure of continuity in the smooth Fr\'echet topology. For fixed $P(0)\in H^s$, the mixed space is sharp when $\gamma\ne0$: the multiplier into $H^{s-\sigma}$ grows as $|k|^{1-\sigma}$ for any $\sigma<1$ at fixed positive time.
\begin{theorem}[Linear evolution in mixed-order Sobolev spaces]\label{thm:linearwp}
For the maintained-source equilibrium and the above mobility assumptions, for every real $s$ the full eight-field linearized evolution has a unique strongly continuous semigroup on the mixed Sobolev space
\begin{equation}
 X_s=(H^s_{\rm per})^3_{(\beta,\zeta,\mu)}\times H^s_{\rm per,(P)}\times H^{s-1}_{\rm per,(N)}\times(H^s_{\rm per})^3_{(Q,I,R_0)}.
\end{equation}
It is bounded on every finite time interval and depends continuously on the initial perturbation in $X_s$. If $\gamma\ne0$, it does not define a bounded solution operator at any fixed positive time on the equal-regularity space $(H^s_{\rm per})^8$. If $\gamma=0$, the equal-regularity space also admits a strongly continuous solution operator.
\end{theorem}
\begin{proof}
The uniformly bounded upper spectral bound and frequency-independent similarity in the three-field block imply a bound $C e^{\omega_*t}$ for its Fourier propagators. The scalar blocks have propagator norm at most one. In the $(P,N)$ block, the heat multiplier is bounded by one and the off-diagonal multiplier has magnitude at most $|\gamma k/\alpha|$. Since $|k|(1+k^2)^{-1/2}\leq1$, the stated mixed norm controls all output components uniformly on finite time intervals. Finite Fourier sums are dense; the uniform estimates extend their solutions uniquely to $X_s$, with strong continuity by approximation. Modewise uniqueness gives uniqueness in this Fourier solution class. Equivalently the generator is the Fourier multiplier with maximal domain $\{u\in X_s:Au\in X_s\}$. If $\gamma\ne0$, choose real single-mode initial $P$ with unit $H^s$ norm and all other components zero. At fixed $t>0$, the $H^s$ norm of $N(t)$ equals $|\gamma k/\alpha|(1-e^{-h\alpha k^2t})$, which is unbounded as $|k|\to\infty$. Rescaling those data by $1/|k|$ gives initial norm tending to zero but output norm bounded away from zero, disproving continuous dependence in the equal-regularity topology. If $\gamma=0$ the off-diagonal multiplier vanishes and the previous estimates apply in equal regularity. \end{proof}

The derivative loss is a direct consequence of microscopic configurational transport in the chosen noncoercive constitutive specialization. Indeed, the axial coefficient $n$ is transported as a density, while the transverse coefficient $p$ is transported as a scalar. At this equilibrium the energy does not penalize $N$ at quadratic order. The mixed regularity result is a precise linear mathematical statement, not evidence that microscopic material physics necessarily has this derivative loss. It identifies a restriction of the present model and a reason to examine physically justified microscopic stiffness or alternative kinetic operators in future work. No such modification is introduced here. In particular, numerical refinement of integrated measures cannot resolve equal-regularity ill-posedness or establish nonlinear well-posedness. For the nonlinear model, multiplication, derivative orders, boundary compatibility, coframe positivity and a priori estimates would all need to be controlled in an appropriate topology. The linear theorem concerns this equilibrium alone, not arbitrary material configurations or the localized numerical benchmark.

\section{Nonlinear microscopic configurational evolution}\label{sec:nonlinearwp}
Hadamard well-posedness \citep{hadamard} requires existence, uniqueness and continuous dependence in specified data and solution spaces. It is distinct from stability of an equilibrium: finite positive growth rates can occur in a well-posed system. In material mechanics one must additionally preserve geometrical admissibility (here, a nondegenerate coframe). The preceding linear theorem provides a precise test but does not prove nonlinear well-posedness of the eight-field evolution. Standard semigroup and parabolic theories \citep{pazy,lunardi,lieberman} provide appropriate analytical tools only after the actual differential orders and function spaces have been identified.

The original constitutive specialization admits a nonlinear family with $b=w=r=q=j=0$, $m=1$, and independent $p,n$. Substitution in the energy covectors and kinetic equations gives zero rates for the six fixed components, even if $p,n$ vary. This is a consistent family of solutions, not a claim that the entire system has unique solutions for such data. With $M_p>0$, $h>0$, $L_s\geq0$, the exact equations are
\begin{equation}\label{eq:nonlinpn}
 p_t=h(M_p+L_sp_Z^2)p_{ZZ},\qquad n_t=hL_s\partial_Z(np_Zp_{ZZ}).
\end{equation}
The microscopic configurational driving density in the positive-pullback convention is $f_s=hp_Zp_{ZZ}$. The physical structural velocity is $V_s=-hL_sp_Zp_{ZZ}$. The $n$ component is a transported density; the $p$ component undergoes both intrinsic relaxation and configurational motion. In particular, a spatially varying $p$ can drive motion of $n$ even though $n$ carries no energy on this family. The phenomenon is not a new phenomenological force: it follows from the common energy and the two-form transformation law.

Let $u=p_Z$ and $\mathscr D(u)=h(M_p+L_su^2)$. On the circle of length $L$ the equations reduce to
\begin{equation}\label{eq:un}
 u_t=\partial_Z(\mathscr D(u)u_Z),\qquad n_t+\partial_Z(V_s n)=0,\qquad V_s=-hL_su u_Z.
\end{equation}
Here $u$ is periodic, with fixed mean $g$; $p$ is affine-periodic with fixed jump $gL$. When $g=0$ all fields are ordinary periodic fields. For a cut specimen $g$ represents a prescribed difference of the coefficient $p$ across the cut, maintained by the chosen boundary constraint; no atomistic source process is inferred from it. The mean of the periodic part of $p$ is conserved because $p_t=\mathscr D(u)u_Z$ is a derivative of a scalar function of $u$. Thus $p$ is recovered uniquely from $u$ and that mean.

The periodic H\"older spaces $C^{2+\theta}_{\rm per}$ and $C^0_{\rm per}$ consist of periodic functions with two derivatives and a $\theta$-H\"older second derivative, and continuous periodic functions, respectively. The parabolic space uses spatial exponent $2+\theta$ and temporal exponent $1+\theta/2$. 

\begin{theorem}[Local nonlinear material evolution on the invariant family]\label{thm:nonlinear}
Fix $0<\theta<1$, $M_p,h>0$, $L_s\geq0$, and a circle of length $L$. Let $u_0\in C^{2+\theta}_{\rm per}$ have mean $g$, let $n_0\in C^0_{\rm per}$, and prescribe the initial mean of $p-gZ$. There is a time $T>0$ and a unique solution of \eqref{eq:un} with $u\in C^{2+\theta,1+\theta/2}$ on the closed space-time cylinder and $n\in C([0,T];C^0_{\rm per})$, where the density equation is understood distributionally. The reconstructed $p$ solves \eqref{eq:nonlinpn}; the coframe stays nondegenerate. For data converging in the indicated initial norms with fixed $g$, solutions exist on a common sufficiently short interval and depend continuously in $C([0,T];C^2)\times C([0,T];C^0)$ for $(u,n)$. If the prescribed additive means of $p-gZ$ also converge, the reconstructed scalar coefficients depend continuously on the data. The scalar parabolic solution also depends continuously in its parabolic H\"older norm. The mean of $u$ and integral of $n$ are preserved; if $n_0\geq0$, then $n\geq0$. This is a local existence, uniqueness and continuous-dependence result for the restricted nonlinear problem, not for all eight fields.
\end{theorem}
\begin{proof}
The scalar equation is $u_t=\mathscr D(u)u_{ZZ}+\mathscr D'(u)u_Z^2$. The coefficient is smooth and $\mathscr D(u)\geq hM_p>0$. The classical local quasilinear parabolic existence and Schauder theory on the periodic domain applies to $C^{2+\theta}$ initial data (there is no spatial boundary compatibility condition); see \citep{lunardi,lieberman,evans}; in particular, the classical H\"older estimates and existence theory in Lieberman, Chapters IV, V and VIII, are used in their periodic setting. It yields the stated scalar regularity and continuous dependence on a common local interval. More explicitly, on bounded solution neighborhoods the coefficients of the difference equation are obtained by integrating the derivatives of the smooth function $\mathscr D(u)u_{ZZ}+\mathscr D'(u)u_Z^2$ along the segment joining two solutions. The leading coefficient remains uniformly positive and all coefficients are bounded in the parabolic $C^{\theta,\theta/2}$ norm. The linear Schauder estimate with initial trace bounds the difference by a constant times the $C^{2+\theta}$ initial difference. The maximum principle gives $\min u_0\leq u\leq\max u_0$; integration gives conservation of its mean.

The physical velocity $V_s$ is continuous in time and continuously differentiable in space, with bounded spatial derivative. Let $X(t,a)$ solve $X_t=V_s(t,X)$, $X(0,a)=a$. Its derivative satisfies
\begin{equation}
 J(t,a)=\partial_aX(t,a)=\exp\left(\int_0^t\partial_Z V_s(\tau,X(\tau,a))\,d\tau\right)>0.
\end{equation}
It follows that $X(t,\cdot)$ is an orientation-preserving diffeomorphism of the circle. The unique continuous distributional density is
\begin{equation}\label{eq:densityflow}
 n(t,X(t,a))=n_0(a)/J(t,a).
\end{equation}
The formula follows by change of variables against a smooth test function; uniqueness follows by transporting test functions by the inverse flow (or approximation of the resulting continuously differentiable test functions). It preserves sign and the signed integral (the total amount for nonnegative data). In particular, $\|n(t)\|_\infty\leq\|n_0\|_\infty\exp(\int_0^t\|\partial_Z V_s(\tau)\|_\infty d\tau)$ during regular evolution. Uniform convergence of $V_s$ and $\partial_ZV_s$, furnished by the scalar solution dependence, implies uniform convergence of the flows, inverse flows and Jacobians by the integral equations and Gronwall's inequality. Uniform continuity of $n_0$ then gives uniform convergence of the density, including for converging initial densities. Reconstruction of $p$ by integration with its fixed periodic-part mean yields its equation since $\partial_Z(p_t-\mathscr D(u)u_Z)=0$ and the mean of this difference is zero. Substitution proves the fixed mesoscopic fields remain admissible. This completes the restricted well-posedness proof.
\end{proof}

The theorem uses asymmetric regularity of microscopic characteristics, in agreement with the linear derivative-loss observation, but does not establish nonlinear evolution in the exact mixed Sobolev space of Theorem~\ref{thm:linearwp}. It uses stronger classical data for $u$ and only continuity of the density. The distinction between a scalar coefficient and a density is essential: a common regularity class imposed without regard to their geometrical roles may be inappropriate. The energy per unit transverse reference area obeys
\begin{equation}
 \frac{d}{dt}\frac h2\int_0^L u^2\,dZ=-h\int_0^L \mathscr D(u)|u_Z|^2\,dZ.
\end{equation}
This controls the source but not a norm of the density. Equation~\eqref{eq:densityflow} instead gives the physical concentration criterion: density is amplified where the accumulated velocity divergence is negative. Even with a positive initial density, eventual singularization is not implied; the finite-time regular flow preserves bounded density as long as its derivative is bounded. For $L_s=0$ there is intrinsic relaxation of $u$ but no density motion. No added stiffness or regularizing diffusivity for $n$ has been introduced. The unrestricted nonlinear system, long-time estimates in the full configuration space, and experimentally validated constitutive mobilities remain open.

For example, on a whole-line chart take $u(Z,0)=u_*\exp[-Z^2/(2\delta^2)]$. Then
\[
V_s=hL_su_*^2 Z\exp[-Z^2/\delta^2]/\delta^2.
\] Its derivative is positive for $|Z|<\delta/\sqrt2$ and negative outside that interval if $L_su_*^2>0$. Outward motion therefore coexists with peripheral compression of a positive transported $n$. This is an initial tendency, not a claim of persistent concentration. The unrestricted nonlinear problem additionally requires estimates for state-dependent differential products; the linear estimates alone do not establish those estimates. In particular, the finite-dimensional instability criterion, the mode-specific axial threshold, the mixed-order linear evolution and the restricted nonlinear existence result address distinct mathematical problems. None proves unrestricted nonlinear well-posedness or singularization.
\section{Computational analysis of configurational evolution}
\subsection{Initial data, numerical methods and five kinetic regimes}

Use a periodic axial interval $L=\pi$, $a=B=c=h=\ell=k_m=1$, $k_0=0.2$ and initial $b=w=0,m=1,p=n=g_{\rm init},q=j=0.5g_{\rm init},r=0.6g_{\rm init}$, where $g_{\rm init}=\exp[-(\sin(Z-L/2)/\sin(0.65))^8]$. The numerical choices are illustrative nondimensional parameters. In particular $k_m$ and the configurational mobilities are not calibrated material data. Compare five regimes: intrinsic-only ($L_d=L_s=0$), intrinsic with mesoscopic transport only ($L_s=0$), intrinsic with microscopic transport only ($L_d=0$), fully coupled evolution, and transport-only (all $M_u=0$). The table compares all five regimes; the figure illustrates three principal regimes. For active intrinsic rates use $M_b=M_w=1$ and other $M_u=0.1$; for active transport use $L_d=L_s=0.02$. No geometry of emerging incompatibility domains is imposed. A periodic Fourier collocation discretization with odd $N=33,65$ nodes and skew-adjoint spectral differentiation implements the same discrete energy gradient and adjoint transport projections. DOP853 uses relative tolerance $2\cdot10^{-8}$, absolute tolerance $2\cdot10^{-10}$, and maximum step $0.003$, on $0\le t\le0.5$. Nonlinear products are evaluated at nodes without dealiasing; two resolutions are only a preliminary check. The discrete energy identity was checked at final states by directional finite differences (absolute residual below $2\cdot10^{-9}$). Sampled energy decreases in each calculation and sampled minimum $m$ exceeds $0.9748$.
\begin{table}[htbp]\centering\small
\caption{Five kinetic regimes at $t=0.5$, $N=65$. The last three columns are integrated squared coefficients. Initial energy is 3.910950; initial mesoscopic incompatibilities vanish.}\label{tab:five}
\begin{tabular}{lrrrr}\toprule
Regime & Energy & $\int(mw)^2$ & $\int b'^2$ & $\int w'^2$\\\midrule
Intrinsic only & 1.296011 & 0.017987 & 0.027476 & 0.015500\\
Intrinsic + mesoscopic & 1.295366 & 0.017921 & 0.027435 & 0.015590\\
Intrinsic + microscopic & 1.223299 & 0.020054 & 0.022067 & 0.019657\\
Fully coupled & 1.222695 & 0.019971 & 0.022027 & 0.019766\\
Transport only & 2.295778 & 0.000000 & 0.000000 & 0.000000\\
\bottomrule\end{tabular}\end{table}
\begin{figure}[!htbp]\centering\includegraphics[width=.78\linewidth]{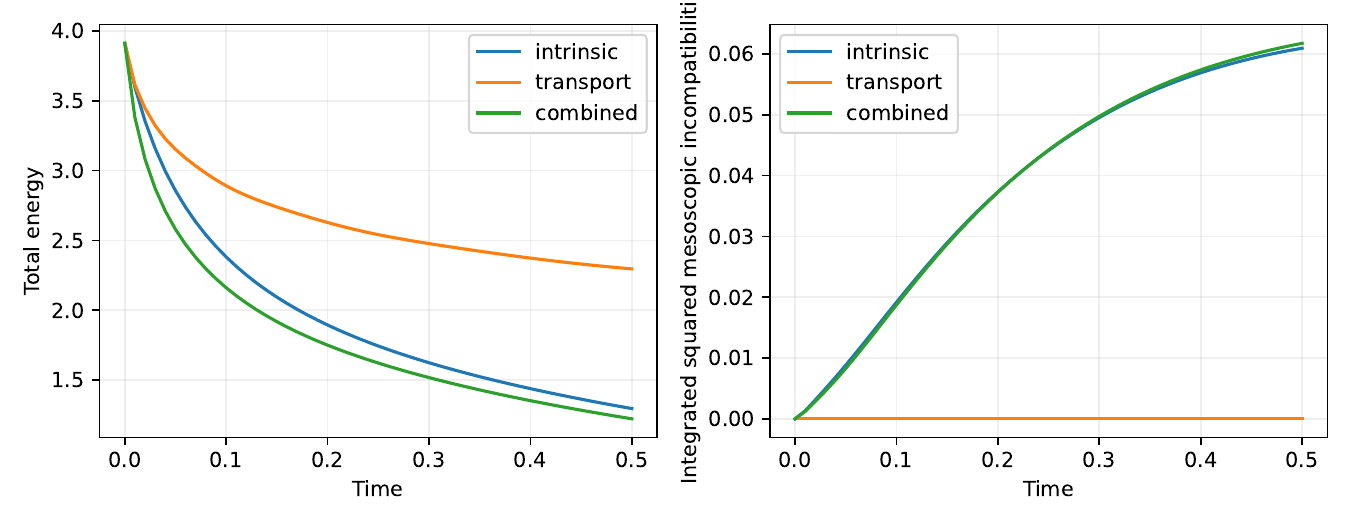}\caption{Identical initial microscopic configuration under three kinetic controls. Pure configurational evolution changes energy and microscopic distributions but preserves mesoscopic compatibility.}\end{figure}
In Table~\ref{tab:five}, the combined regime has nonzero mesoscopic strengths. The mean squares of the three mesoscopic components in the interior band $|Z-L/2|<0.45$ are $0.014676,0.016184,0.005692$; in the boundary band $0.45\leq|Z-L/2|\leq0.85$ they are $0.006169,0.003816,0.013484$. This demonstrates interior torsion and boundary-enhanced curvature in the axial diagnostic sense. The bands are fixed relative to the initial profile; tracking an evolving microscopic domain requires additional tests. Configurational redistribution changes the strengths relative to intrinsic-only evolution; integrated curvature is about 27.5 percent larger at the chosen final time. For combined evolution, changing from 33 to 65 nodes changes final energy by $5.2\cdot10^{-5}$ and each mesoscopic integrated square by less than $6\cdot10^{-6}$. The transport-only final microscopic configurational force norm is more resolution sensitive (5.78 versus 5.66), warranting additional refinement. These tests verify a basic generation--redistribution distinction, not persistent separated structures or repeated generations. Long-time behavior, physical calibration, nonperiodic boundaries, and three-dimensional geometry remain open.

\subsection{Comparative analysis of five kinetic regimes}
To isolate the two transport pathways, compare the single-generator controls with the three principal regimes. All constitutive coefficients and initial data are unchanged. The results in Table~\ref{tab:five} quantify the indirect pathway: adding microscopic transport increases the final curvature square by about $26.8\%$, whereas adding mesoscopic transport alone increases it by $0.58\%$. The combined increase is $27.5\%$. These differences compare nonlinear trajectories and are not additive independent effects. Relative to intrinsic-only evolution, the fully coupled run increases the squared connection-induced torsion by about 11.0 percent, decreases squared shear torsion by 19.8 percent and increases squared curvature by 27.5 percent. The sum of these fixed-reference squared diagnostics increases by only about 1.3 percent, indicating selective redistribution rather than uniform amplification.

\subsection{Signed forces and local redistribution}
The force decomposition $f_d=f_d^{(d)}+f_d^{(s)}$ distinguishes intrinsic mesoscopic energetic contributions from microscopically induced ones. For the combined run the initial norms of $f_d,f_s$ are $0.62847,48.85612$; at $t=0.5$ they are $0.25181,1.87245$. At that time $\int f_d^{(d)}f_d^{(s)}dZ=-0.00704$, indicating partial integrated opposition rather than pointwise cancellation. The relative velocity has an $L^2$ norm of $0.03881$. The sampled velocity gradients range from approximately $-0.0103$ to $0.0250$ at the mesoscopic level and $-0.2241$ to $0.1913$ at the microscopic level. Compression and expansion thus coexist locally. A reconstruction at $N=97$ additionally measures regional organization using $\rho_d=(mw)^2+b'^2+w'^2$ and $\alpha=0.2$. At $t=0.5$, the interior (distance from the interface greater than $0.12$) contains $99.31\%$ and $99.62\%$ of the squared microscopic translational and rotational two-form measures, but only $87.41\%$ and $84.79\%$ of the corresponding squared source measures. The interface band contains $10.28\%$ and $12.40\%$ of the source measures. With $\alpha=0.4$ these interface fractions increase to $24.17\%$ and $28.74\%$. At the first threshold the interface occupies about 15.23 percent of the interval; the source fractions are below this volume fraction. Thus the relative boundary association does not establish above-average interface enrichment. Interior two-form organization can coexist with relative boundary association of nonclosure, but the result depends on the diagnostic threshold (Appendix~\ref{app:radial}); it does not demonstrate a surrounding shell or persistent separation.
\begin{figure}[!htbp]\centering\includegraphics[width=.88\linewidth]{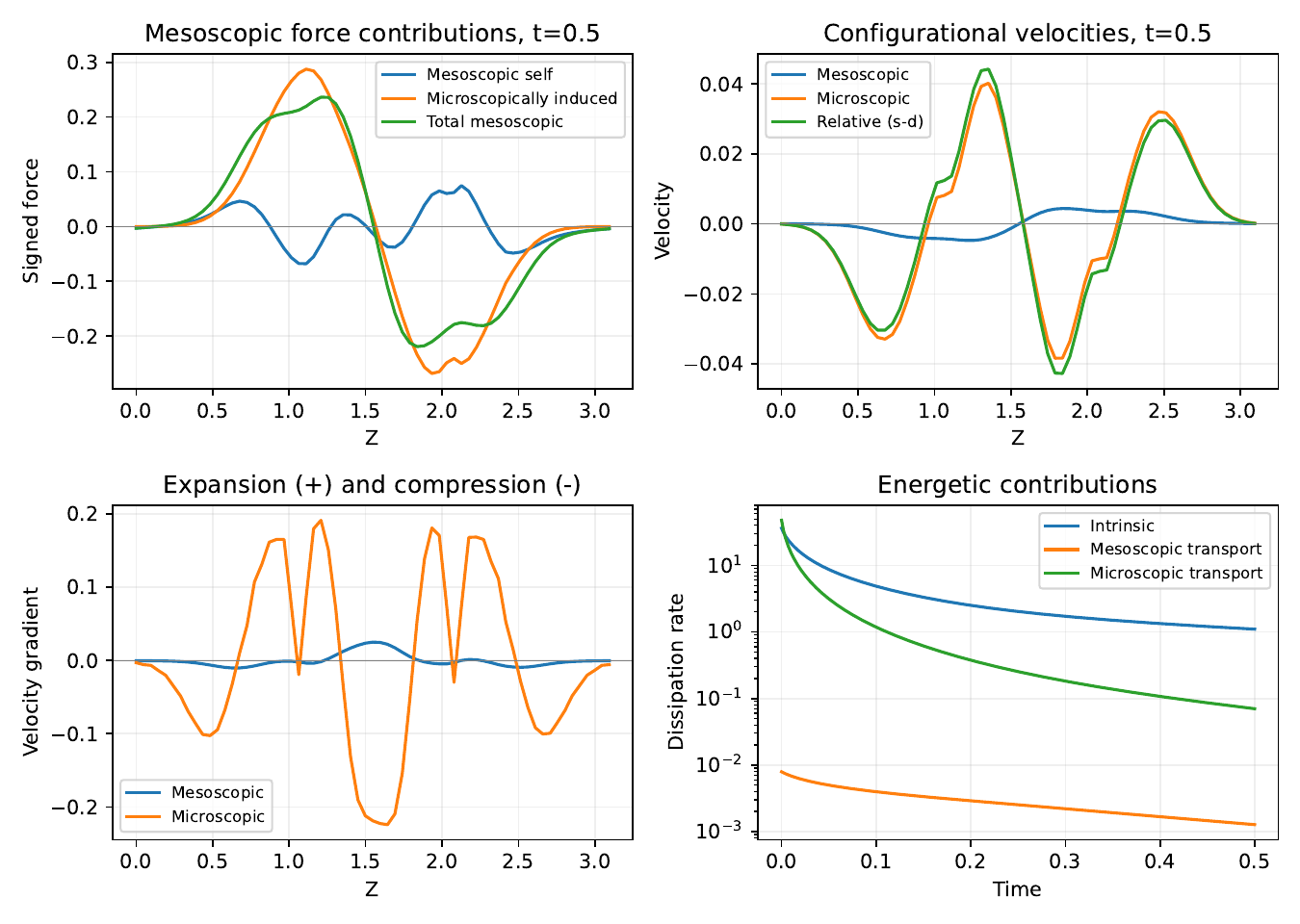}\caption{Signed forces, velocities, local velocity gradients and dissipation rates for combined evolution on 65 nodes. Negative velocity gradients indicate configurational compression.}\end{figure}

\subsection{Production and transport contributions to curvature}
\begin{proposition}[Direct transport and intrinsic curvature production]
For a smooth periodic axial solution with constant $M_w$ and $V_d=-\nu_d$, the integrated squared curvature $I_\Omega=\int_0^Lw'^2dZ$ satisfies
\[\dot I_\Omega=2\int_0^L w'(M_wF_w)'dZ-\int_0^L V_d'w'^2dZ.\]
Microscopic transport has no separate direct term in this identity, but modifies $F_w$ through the evolving microscopic fields.
\end{proposition}
\begin{proof}
Differentiation of the rate equation for $w$ and periodic integration by parts give
\begin{align}
\dot I_\Omega&=2\int w'(M_w F_w)'dZ+2\int w'(\nu_dw')'dZ\\
&=2\int w'(M_w F_w)'dZ-\int V_d'w'^2dZ.
\end{align}
\end{proof}
The second term is direct mesoscopic configurational redistribution; the first includes the response to evolving microscopic fields. Numerical integration of the discrete rates along the fully coupled trajectory gives approximately $0.01973706$ from intrinsic production and relaxation and $0.00002888$ from direct mesoscopic transport. The sum $0.01976594$ agrees with the final value $0.01976632$ within time quadrature error. The direct term is only about $0.15\%$ of that accumulated net change. This is a signed net contribution, not a measure of total absolute activity. This fraction is not the total effect of configurational motion: comparison with the intrinsic-only run demonstrates that transport alters the intrinsic contribution through reciprocal excitation. The discrete calculation uses the derivative of the product, not an assumption of an exact discrete Leibniz rule.

The accumulated intrinsic, mesoscopic configurational and microscopic configurational dissipations from 501 sampled times are approximately $1.94436,0.00145,0.74362$. Their sum $2.68943$ differs slightly from the actual energy loss $2.68825$ because the dissipation integral is evaluated by temporal quadrature. The discrete differential identity is independently checked by directional energy differences. No universal dominance of the microscopic force is inferred.

\subsection{Separate spatial and temporal refinement}
Separate temporal and spatial refinement results are preserved in the supplementary research notes. Spatial refinement changes final integrated squared curvature by approximately $2.2\cdot10^{-8}$; temporal refinement changes it by less than $10^{-12}$. These tests concern selected global diagnostics, not continuum convergence or well-posedness.
\subsection{Independent checks of the spectral and transport results}
The supplementary research notes preserve the numerical spectral and derivative-transfer checks, including the reproducible script \texttt{revision11\_checks.py}. The following nonlinear computation illustrates force-driven density redistribution.
Third, solve the nonlinear family \eqref{eq:un} with $h=M_p=L_s=1$, $u(0,Z)=1+0.25\cos Z$, $n(0,Z)=1$, and $L=2\pi$. Centered conservative face fluxes on a uniform periodic grid are integrated by DOP853 (relative tolerance $2\times10^{-9}$, absolute tolerance $10^{-11}$). No numerical diffusivity is explicitly added to $n$. This is a smooth short-time test, not a general positivity-preserving scheme. The physical velocity initially points toward the source minimum from both sides; hence the initially uniform density develops enrichment there. The source simultaneously relaxes. Both means are conserved to roundoff by the flux discretization. The computed density remains positive in this test and its nonuniformity emerges from the force-driven evolution, not from a prescribed density profile.
\begin{table}[htbp]\centering
\caption{Nonlinear microscopic motion at $t=0.25$; initial mean energy $0.515625$.}\label{tab:nonlinearcheck}
\begin{tabular}{rrrrr}\toprule
Grid points&Mean energy&$\min n$&$\max n$&RMS$(n-1)$\\\midrule
64&0.50575530&0.949524&1.045205&0.034720\\
128&0.50575182&0.949507&1.045224&0.034736\\
256&0.50575094&0.949503&1.045228&0.034740\\\bottomrule
\end{tabular}
\end{table}
\begin{figure}[htbp]\centering
\includegraphics[width=.60\textwidth]{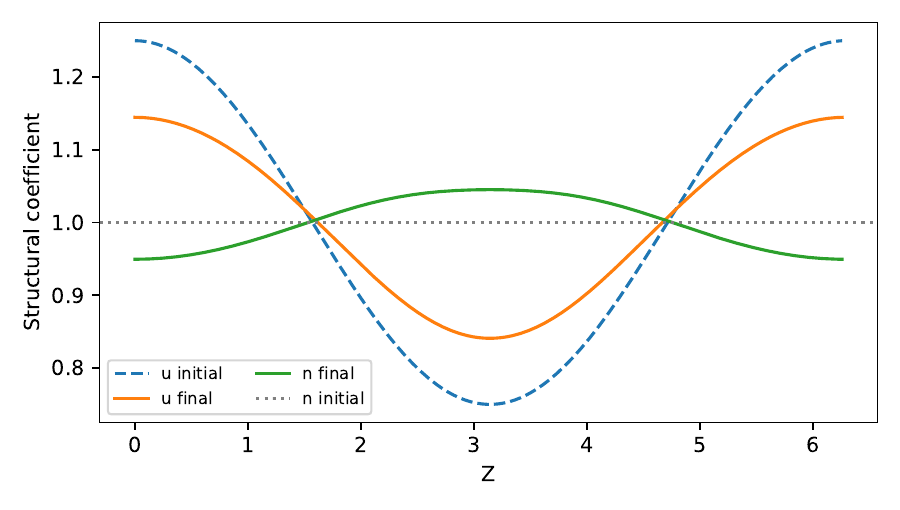}
\caption{Nonlinear source relaxation and configurationally driven redistribution of an initially uniform microscopic density. The initial microscopic source is nonuniform, but the density profile at the final time is computed rather than imposed.}\label{fig:nonlinearcheck}
\end{figure}
The three numerical exercises complement the previous localized eight-field benchmark without changing its material parameters. They do not establish localization into singular structures, a nonlinear instability threshold for unrestricted initial data, or convergence of every field of the full model.

\subsection{Signed microscopic contributions and spatial widths}
To isolate one energetic interaction, consider scalar source profiles $S_i=a_i\exp[-(Z-Z_i)^2/(2\delta_i^2)]$ on the whole line. With fixed profiles and separation $D=Z_2-Z_1>0$, the cross contribution to $h\int(S_1+S_2)^2/2$ is
\[
 E_{\rm int}=Ca_1a_2e^{-D^2/(2\sigma^2)},\quad
 C=h\sqrt{2\pi}\delta_1\delta_2/\sigma,\quad \sigma^2=\delta_1^2+\delta_2^2.
\]
The generalized force $-dE_{\rm int}/dD=Ca_1a_2D e^{-D^2/(2\sigma^2)}/\sigma^2$ increases separation for equal signs and decreases it for opposite signs under a positive scalar mobility for $D$. Its nonzero magnitude is maximal at $D=\sigma$. This restricted calculation is not a general force law for deforming source profiles. Compensation of signed sources, motion of extrema, and transport of underlying characteristics are different phenomena. For tensor-valued sources the relevant constitutive pairing also depends on internal orientation.

In the coupled axial model, at $b=w=0,m=1,q=j=0$, the intrinsic rates are $b_t=M_bhp'r$ and $w_t=-M_whnr$. Changing the relative signs changes the orientation of these rates, and their spatial derivatives determine initial incompatibility production. Even identical initial $S^1=p' dV$ need not imply identical evolution when the other independent characteristics differ. The reciprocal term $F_r=hb p'-(hb^2+h+k_0)r-hwn$ changes as the mesoscopic fields evolve. The sign of a single source cannot determine the full interaction.

We illustrate this dependence using the full axial equations on a periodic interval of length $2\pi$, with $a=B=c=h=\ell=k_m=1$, $k_0=0.2$, $L_d=L_s=0.02$, $M_b=M_w=1$ and all other intrinsic mobilities $0.1$. Write $B_{c,s}(Z)=\exp[(\cos(Z-c)-1)/s^2]$, $l=B_{-0.7,0.4}$, $v=B_{0.7,0.4}$, $C_0=B_{0,0.8}$. Initially $b=0.15C_0,w=0.1C_0,m=1,n=0.3C_0,r=0.4(l+v),q=j=0$. Set $p'=l\pm v-\langle l\pm v\rangle$ and recover the zero-mean periodic $p$ by Fourier integration. Only the sign of the second contribution is changed. The compensating background differs between cases, and the actual source is $A=p'-rb$, so this is a comparison of signed contributions, not a pure same-sign versus opposite-sign source experiment.

Fourier collocation with 65 and 97 points and adaptive RK45 (relative tolerance $10^{-7}$, absolute tolerance $10^{-9}$, maximum step $0.001$) gives the following values at $t=0.2$, reproduced by the supplementary script \texttt{sign\_test.py}. Both resolutions agree to the digits shown.
\begin{table}[htbp]\centering
\caption{Initial and final energy and squared mesoscopic incompatibility measures in the signed-contribution test.}
\begin{tabular}{lrrrr}\toprule
&\multicolumn{2}{c}{Plus contribution}&\multicolumn{2}{c}{Minus contribution}\\
&Initial&Final&Initial&Final\\\midrule
$\Pi$&0.572011&0.497398&0.856132&0.716349\\
$\int(b')^2dZ$&0.021472&0.017137&0.021472&0.018384\\
$\int(w')^2dZ$&0.009543&0.001751&0.009543&0.001750\\\bottomrule
\end{tabular}
\end{table}
The shear-related measure decreases by about 20.2 and 14.4 percent respectively, whereas the rotational measure decreases by about 81.7 percent in both cases. This illustrates selective sensitivity to the chosen microscopic initial data, not a universal sign rule. The compensating periodic background and unequal initial energies preclude attributing the difference to source sign alone. Neither integrated measure determines spatial compression or boundary accumulation. Tests varying amplitudes and widths independently, and regional diagnostics for this new example, remain future work.
\section{Discussion and conclusions}
Our analysis establishes a geometrical coupling between independent microscopic incompatibility content and evolving mesoscopic material geometry. The mode-specific instability threshold and the mixed-order linear well-posedness theorem identify two distinct consequences of that coupling: a finite-frequency instability and a high-frequency transfer of derivatives. The restricted nonlinear parabolic--transport family supplies a further existence and uniqueness result. Together these results connect geometrical coupling, configurational dynamics, instability and mathematical well-posedness. We derive distinct contributions of regular force stress and couple stress to distributed defect driving; reciprocal source excitation supplies another pathway even in initially compatible mesoscopic material. Configurational motion redistributes existing characteristics and, through the common energy, changes subsequent intrinsic excitation. We distinguish relative transport and intrinsic production through the exact source identities. Pure mesoscopic transport preserves compatibility, while reciprocal excitation can generate both torsion and curvature. Using five kinetic controls, we find substantially greater effects of microscopic transport on curvature production than direct mesoscopic transport for the selected initial data and mobilities. Separate refinement supports the integrated comparison but does not prove general convergence. The independent mode tests and nonlinear invariant-family computation verify the derivative transfer and force-driven density redistribution.

Using the axial diagnostics, we distinguish predominantly interior microscopic fields from relatively boundary-associated sources; the latter association does not establish above-average interface enrichment. The radial test (Appendix~\ref{app:radial}) demonstrates conditional exterior enrichment surrounding a mesoscopic region, without a prescribed microscopic shell. Neither establishes an unrestricted three-dimensional shell or persistent localization. Structural redistribution can also change the macroscopic energetic reaction, as studied in the companion work of \citet{paper3a}. The selected constitutive law has noncoercive microscopic components, and the axial family is not an unrestricted three-dimensional constitutive theory. The spectral threshold is mode-specific. The complete linearization at the maintained-source equilibrium admits a strongly continuous evolution in the stated mixed Sobolev space, but microscopic configurational transport can cause loss of continuous dependence in equal regularity. This limitation is independent of the finite-frequency physical instability. We establish local nonlinear existence, uniqueness and continuous dependence for the invariant microscopic family in Theorem~\ref{thm:nonlinear}; the unrestricted nonlinear evolution remains open. Mobilities and stiffnesses are illustrative rather than experimentally calibrated. Future investigations should address physical calibration, mechanically loaded planar redistribution and rotation, direct microscopic mechanical coupling, longer-time evolution and rigorous analysis of localization. Singularization, bond deterioration and loss of cohesion are excluded from the present work.
\paragraph{Data and reproducibility.} The accompanying ancillary files include the signed-contribution test, the axial diagnostic and radial scripts, tables and figures, the earlier computational archive contents, and a separate dense trigonometric differentiation implementation of the principal axial benchmark. The latter checks the implementation using an equivalent Fourier spatial approximation, not an independent continuum convergence theorem.
\appendix
\section{Componentwise formulation of the reduced axial model}\label{app:axialcovectors}
The microscopic negative energy covectors for the energy in Section~\ref{sec:eight} are
\begin{align}
F_p&=hA',&F_n&=-hwH,\\
F_q&=\ell q''-hmG-k_0q,&F_j&=-hbG-\ell wJ-k_0j,\\
F_r&=hbA-hH-k_0r.
\end{align}
Together with the three mesoscopic covectors in Section~\ref{sec:eight}, these specify the complete reduced kinetic equations.
\section{Radial model of configurational redistribution}\label{app:radial}
For any nonnegative microscopic measure with positive total integral and diagnostic regions of positive volume, the regional fraction $Q_j$ is its integral over a diagnostic region divided by its total integral; enrichment is $Q_j/(|\mathcal D_j|/|\mathcal B|)$. Both depend on the chosen threshold and band; neither is absolute accumulation. Signed forms, rather than their squared norms, enter energetic interactions. For instance, $T_s=\lambda T_d$, $\Omega_s=\lambda\Omega_d$ imply $S=d\lambda\wedge T_d$, $\R=d\lambda\wedge\Omega_d$. Opposite interface slopes give opposite source signs only for nonvanishing wedge products and consistent transverse orientations; an axial gradient wedged with an axial two-form gives zero.

To examine exterior redistribution rather than axial boundary association, consider a reference disk per unit axial length with zero connection, $e_d^3=m\,dz$, closed planar coframes transported by the mesoscopic generator, $T_s=0$ and $\Omega_s^1{}_3=q\,dx\wedge dy$ (with its skew partner). Then $T_d^3=dm\wedge dz$, $S^1=-mq\,dV$ and $\R=0$. The planar coframes remain closed under their Lie transport; the energy is independent of them. Freeze the remaining intrinsic modes and take the restricted energy
\[
 \Pi=\int\left[\tfrac a2|\nabla m|^2+\tfrac{k_m}2(m-1)^2+\tfrac12(hm^2+k_0)q^2\right]dA.
\]
With $F_m=a\Delta m-k_m(m-1)-hmq^2$ and $\mu=(hm^2+k_0)q$, the restricted negative energy variation and compensated transport give
\[
 m_t=(M m^2+L_d|\nabla m|^2)F_m,\qquad
 q_t=\operatorname{div}(L_s q^2\nabla\mu).
\]
The physical microscopic velocity is $-L_s q\nabla\mu$. For positive $q$ and $L_s>0$, outward radial motion occurs precisely when $-(hm^2+k_0)q_r>2hmqm_r$. An elevated central $m$ decreasing radially generates outward motion initially for uniform $q$; a depression increasing radially instead gives inward initial motion for uniform $q$. Other microscopic profiles can reverse this tendency. Temporal decrease of $m$ alone does not determine the velocity direction; the reciprocal term $-hmq^2$ changes the mesoscopic evolution. With no normal flux (and homogeneous Neumann data for $m$), $\int q\,dA$ is conserved and $\dot\Pi=-\int[(M m^2+L_d|\nabla m|^2)F_m^2+L_s q^2|\nabla\mu|^2]dA$ for smooth solutions.

\begin{figure}[H]\centering
\includegraphics[width=.43\linewidth]{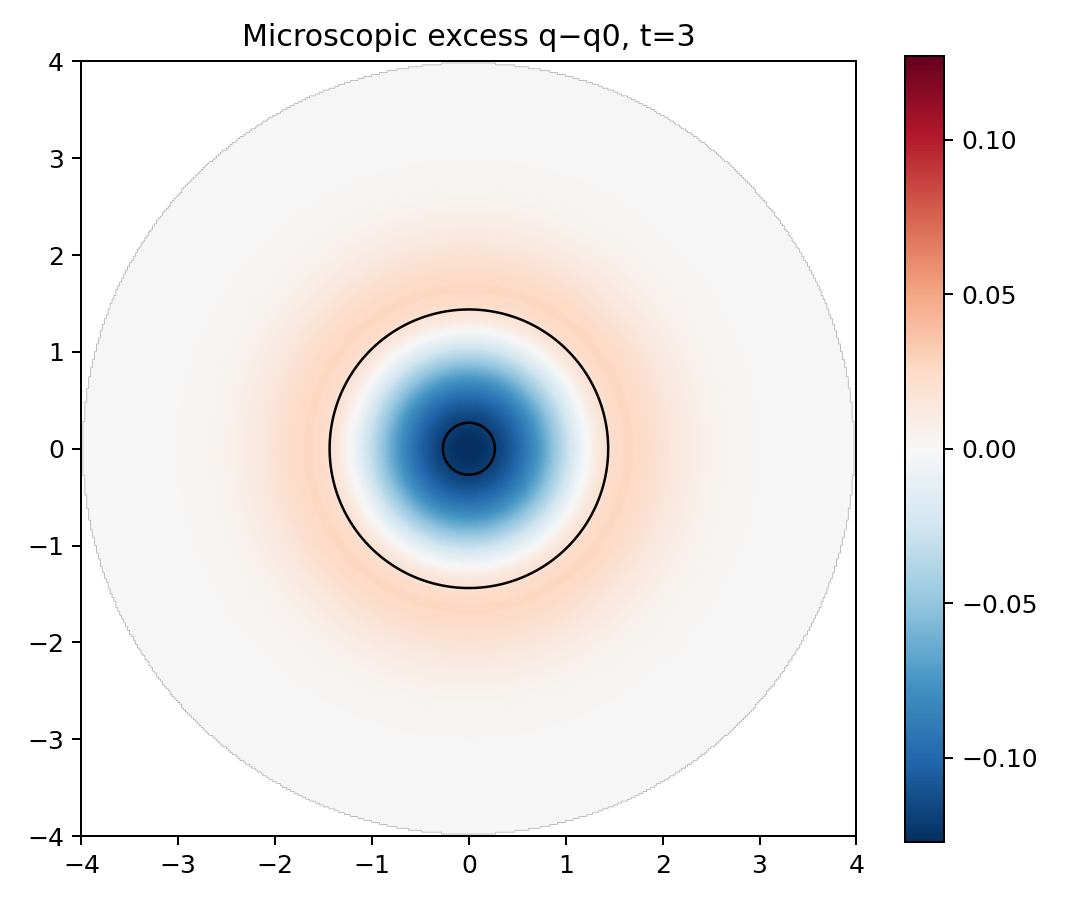}
\caption{Computed microscopic excess $q-0.4$ at $t=3$ (192 cells); black contours bound the mesoscopic region at $\alpha=0.2$. Initially $q$ is uniform. The annulus is excess relative to a nonzero background, not a shell containing all microscopic material.}\label{fig:radial}
\end{figure}

Take nondimensional $a=0.15$, $k_m=0.5$, $h=1$, $k_0=0.2$, $M=0.12$, $L_d=0.04$, $L_s=0.5$, disk radius $4$, $m(0,r)=1+0.8\max(1-(r/1.8)^2,0)^4$, and $q(0,r)=0.4$. The compactly supported bump is $C^3$ across its support boundary, rather than infinitely differentiable. A conservative radial finite-volume calculation (96 and 192 cells, DOP853) generates an annulus of positive excess $[q-0.4]_+$. At $t=1$ the peak is $0.4296$ at $r=1.427$ (192 cells), and $82.7\%$ of the excess lies beyond the outer radius $1.313$ of the domain $\rho_d=|\nabla m|^2\ge0.2\max\rho_d$ (96 cells: $80.1\%$); at $t=3$ the fraction is $92.4\%$. Varying the threshold from $0.1$ to $0.4$ gives $68.6$--$93.6\%$ at $t=1$. With either $L_s=0$ or coupling removed, $q$ remains uniform. Reversing the initial bump amplitude to $-0.5$ instead gives central enrichment. Thus exterior redistribution is conditional, not universal. The excess surrounds the mesoscopic region in the radial planar test (Figure~\ref{fig:radial}); a microscopic background remains. Radial symmetry is imposed; spontaneous symmetry breaking, a closed three-dimensional shell and long-time persistence are not established.

\section*{Declarations}
\paragraph{Funding.} No funding was received for this work.
\paragraph{Competing interests.} The author declares no financial or nonfinancial competing interests relevant to this work.
\paragraph{Data and code availability.} The accompanying ancillary files supply the diagnostic and radial computations, earlier computational materials, and the independent axial implementation.
\paragraph{Use of generative artificial intelligence.} ChatGPT assisted with mathematical exposition, examination of derivations, computational implementation and editorial revision. The author is responsible for the scientific content and final manuscript.
\begingroup\small\raggedright\endgroup
\end{document}